\pdfoutput=1
\documentclass[11pt,a4paper]{article}

\usepackage[T1]{fontenc}
\usepackage[utf8]{inputenc}
\usepackage{lmodern}
\usepackage{microtype}
\usepackage[margin=1in]{geometry}
\usepackage{amsmath,amssymb,amsthm,mathtools}
\usepackage{enumitem}
\usepackage{booktabs}
\usepackage{tikz}
\usetikzlibrary{arrows.meta,positioning,calc,fit,backgrounds}
\usepackage[colorlinks=true,linkcolor=blue!60!black,citecolor=green!45!black,urlcolor=blue!60!black]{hyperref}
\usepackage[nameinlink,noabbrev]{cleveref}

\theoremstyle{plain}
\newtheorem{theorem}{Theorem}[section]
\newtheorem{lemma}[theorem]{Lemma}
\newtheorem{proposition}[theorem]{Proposition}

\theoremstyle{definition}

\theoremstyle{remark}

\newcommand{\R}{\mathbb{R}}
\newcommand{\E}{\mathbb{E}}
\renewcommand{\P}{\mathbb{P}}
\newcommand{\1}{\mathbf{1}}
\newcommand{\odd}{\operatorname{odd}}
\newcommand{\cc}{\operatorname{cc}}
\newcommand{\supp}{\operatorname{supp}}
\newcommand{\rank}{\operatorname{rank}}
\newcommand{\rec}{\operatorname{rec}}
\newcommand{\vis}{\operatorname{vis}}
\newcommand{\cross}{\operatorname{cross}}
\newcommand{\charge}{\operatorname{charge}}
\newcommand{\degp}{\deg_{+}}
\newcommand{\OPT}{\mathrm{OPT}}
\newcommand{\LP}{\mathrm{LP}}
\newcommand{\Tblk}{T_{\mathrm{blk}}}
\newcommand{\Gblk}{G_{\mathrm{blk}}}
\newcommand{\cN}{\mathcal{N}}
\newcommand{\cJ}{\mathcal{J}}
\newcommand{\cW}{\mathcal{W}}
\newcommand{\cZ}{\mathcal{Z}}
\newcommand{\cP}{\mathcal{P}}
\newcommand{\symdiff}{\mathbin{\triangle}}
\newcommand{\uplusdot}{\mathbin{\uplus}}

\numberwithin{equation}{section}

\title{The Integrality Gap for Path TSP is \texorpdfstring{$3/2$}{3/2}}
\author{%
  Hong Li\\[2pt]
  \small School of Mathematics and Statistics, Yunnan University\\
  \small \texttt{honglimath@126.com}%
}
\date{}

\begin{document}

\maketitle

\begin{abstract}
We prove that the integrality gap of the standard Held--Karp linear programming relaxation for metric $s$-$t$ Path TSP is $3/2$. This matches the well-known lower bound and improves the previous upper bound of $1.5273$ by Zhong (2020). The proof is constructive: a deterministic polynomial-time algorithm rounds any feasible solution $x$ of the relaxation into a path from $s$ to $t$ that visits every vertex exactly once and costs at most $\frac{3}{2} c^\top x$, where $c$ is the vector of edge costs. For TSP, Wolsey's analysis of Christofides' algorithm bounds the cost of a minimum spanning tree by $c^\top x$ and the cost of correcting its parity by $\frac{1}{2} c^\top x$. For Path TSP, the parity bound can fail only on cuts of $x$-value below $2$, so we raise $x$ on such cuts; the bound then holds with the raised vector in place of $x$. We sample a spanning tree from $x$ and follow the scheme of Seb\H{o} and van Zuylen (2019): keep part of the tree as a forest and drop the other tree edges, correct the parity of the forest, and reconnect it. Since the parity correction already provides part of the connectivity, reconnecting the forest can cost less than the dropped tree edges, and this saving can pay for the extra cost of raising $x$. We change how the forest and the parity correction are constructed and analyzed, so that the saving we guarantee exactly offsets this extra cost. A key ingredient behind this connectivity is a strengthened cycle decomposition.
\end{abstract}

%======================================================================
\section{Introduction}\label{sec:intro}
%======================================================================

\subsection{Model and Result}\label{sec:model}

In the metric $s$-$t$ Path Traveling Salesman Problem (\emph{Path TSP}), we are given a complete undirected graph $G = (V, E)$ on $n = |V| \ge 2$ vertices, nonnegative edge costs $c \colon E \to \R_{\ge 0}$ satisfying the triangle inequality, and two distinct endpoints $s, t \in V$. The objective is to find a minimum-cost path from $s$ to $t$ in $G$ that visits every vertex exactly once.

For any vertex subset $S \subseteq V$, let $E(S)$ be the set of edges with both endpoints in $S$, and let $\delta(S)$ be the set of edges with exactly one endpoint in $S$; we write $\delta(v) := \delta(\{v\})$, $x(B) := \sum_{e \in B} x_e$, and $c(B) := \sum_{e \in B} c_e$ for $B \subseteq E$. The standard \emph{Held--Karp linear programming relaxation} for Path TSP is
\begin{equation}\label{eq:hk-lp}
\begin{aligned}
\min \quad & c^\top x \\
\text{s.t.} \quad
& x(\delta(S)) \ge 2 &&\quad \forall\, \emptyset \neq S \subseteq V \setminus \{s, t\}, \\
& x(\delta(S)) \ge 1 &&\quad \forall\, \{s\} \subseteq S \subseteq V \setminus \{t\}, \\
& x(\delta(v)) = 2 &&\quad \forall\, v \in V \setminus \{s, t\}, \\
& x(\delta(v)) = 1 &&\quad \forall\, v \in \{s, t\}, \\
& x_e \ge 0 &&\quad \forall\, e \in E.
\end{aligned}
\end{equation}
The \emph{integrality gap} of~\eqref{eq:hk-lp} is the supremum of $\OPT / \LP$ over all metric instances with $\LP > 0$, where $\OPT$ is the minimum cost of such a path and $\LP$ is the optimal value of~\eqref{eq:hk-lp}.

The integrality gap of~\eqref{eq:hk-lp} is at least $3/2$, already for unit-weight graph metrics (see, e.g.,~\cite{AnKleinbergShmoys2015}). We prove a matching upper bound, constructively.

\begin{theorem}\label{thm:main}
The integrality gap of the Held--Karp relaxation~\eqref{eq:hk-lp} for Path TSP equals $3/2$. Moreover, there is a deterministic polynomial-time algorithm that, given a Path TSP instance $(G, c, s, t)$ and any feasible solution $x$ to~\eqref{eq:hk-lp}, computes a path from $s$ to $t$ that visits every vertex exactly once and costs at most $\frac{3}{2} c^\top x$.
\end{theorem}

\subsection{Main Idea}\label{sec:main-idea}

Christofides' algorithm for tours computes a minimum spanning tree and adds a \emph{parity correction}, a set of edges that gives every vertex degree the required parity: even for tours, and odd exactly at $s$ and $t$ for paths. In other words, if $Q$ is the set of vertices whose degree parity must change, a parity correction is a \emph{$Q$-join}: an edge set in which exactly the vertices of $Q$ have odd degree. Wolsey's proof that the algorithm stays within $\frac{3}{2} c^\top x$ rests on two integrality results. By the integrality of the spanning tree polytope, the tree costs at most $c^\top x$. By the integrality of the $Q$-join polyhedron, due to Edmonds and Johnson~\cite{EdmondsJohnson1973}, a cheapest $Q$-join costs at most $c^\top z$ for every $z \ge 0$ with $z(\delta(S)) \ge 1$ on all cuts $\delta(S)$ such that $|S \cap Q|$ is odd. The Held--Karp relaxation for tours has $x(\delta(S)) \ge 2$ on every cut, so $z = x/2$ qualifies for every $Q$, and the parity correction costs at most $\frac{1}{2} c^\top x$. The Held--Karp relaxation for Path TSP requires only $x(\delta(S)) \ge 1$ on cuts that separate $s$ from $t$, and $x/2$ can fail only on the cuts of $x$-value below $2$, which An, Kleinberg, and Shmoys~\cite{AnKleinbergShmoys2015} named \emph{narrow cuts}. We add a vector $u \ge 0$ to $x$ that raises the narrow cuts to value at least $2$, so that $(x + u)/2$ qualifies and the parity correction costs at most $\frac{1}{2}(c^\top x + c^\top u)$; the term $\frac{1}{2} c^\top u$ is the extra cost of raising $x$.

To pay for this extra cost, we follow the scheme of Seb\H{o} and van Zuylen~\cite{SeboVanZuylen2019}: drop some edges of a spanning tree, correct the parity of the resulting forest, and connect the parts that are still disconnected with two copies of a cheapest connecting forest. Dropping tree edges saves their cost, and this saving pays for part of the parity correction and for the reconnection. The parity correction also helps with the reconnection, since it must cross every narrow cut that the forest no longer crosses. Seb\H{o} and van Zuylen note that the reconnection cost seems to be the bottleneck of their approach. This cost arises when an edge of the parity correction crosses several of these narrow cuts at once: the edge then connects two parts of the forest that lie far apart, and the parts in between may have to be reconnected separately.

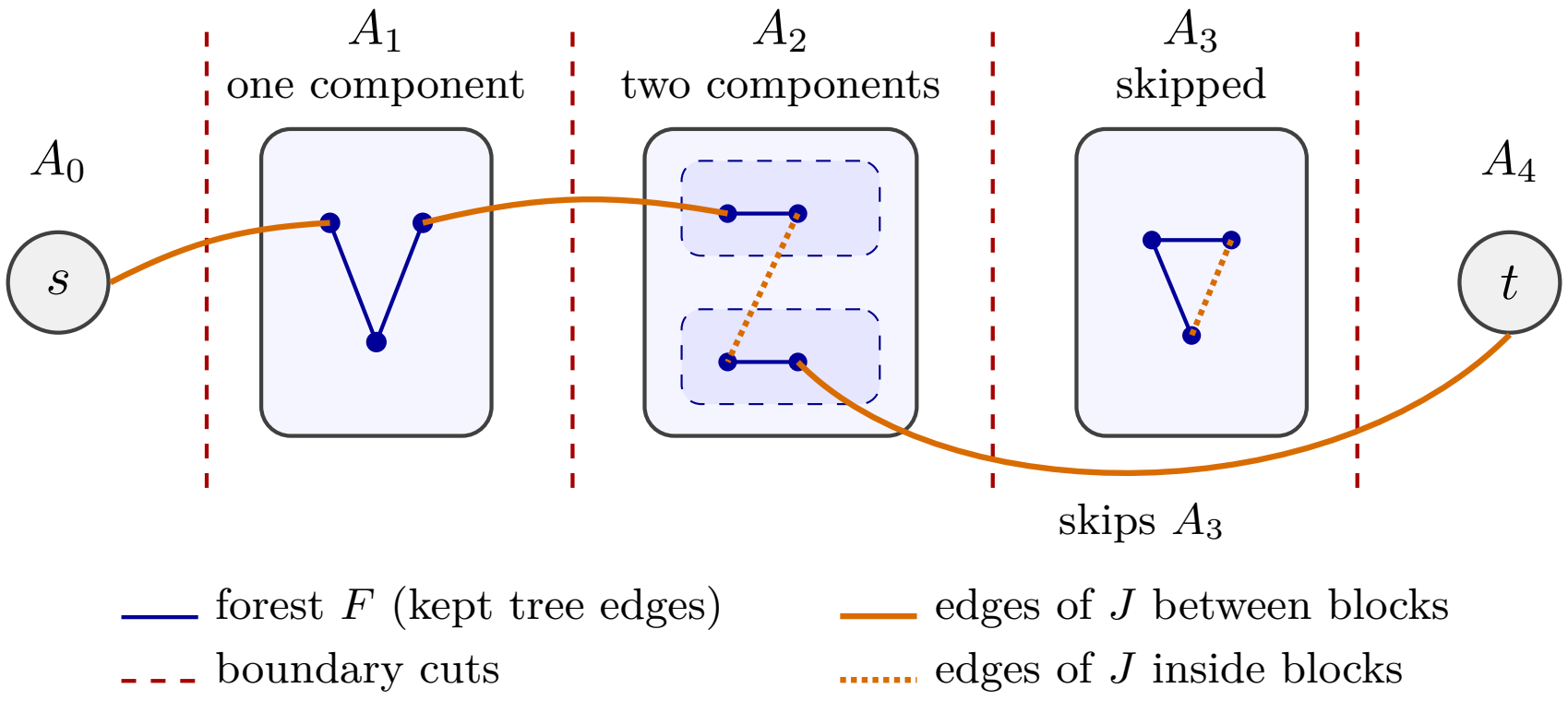
\begin{figure}[htbp]
\centering
\begin{tikzpicture}[
  scale=0.95,
  block/.style={draw=black!75, rounded corners=6pt, thick, fill=blue!4, minimum width=1.65cm, minimum height=2.2cm},
  ep/.style={draw=black!75, circle, thick, fill=gray!12, minimum size=0.72cm, inner sep=1pt},
  comp/.style={draw=blue!55!black, dashed, rounded corners=4pt, fill=blue!10, inner sep=4pt},
  cutline/.style={draw=red!65!black, dashed, thick}
]
  \node[ep] (A0) at (0,0) {$s$};
  \node[above=6pt of A0, font=\small] {$A_0$};

  \node[block] (A1) at (2.4,0) {};
  \node[above=3pt of A1, font=\small, align=center, inner sep=1pt] {$A_1$\\[-1pt] {\footnotesize one component}};
  \fill[blue!60!black] (2.05,0.45) circle (2.2pt) (2.75,0.45) circle (2.2pt) (2.4,-0.45) circle (2.2pt);
  \draw[blue!60!black, thick] (2.05,0.45) -- (2.4,-0.45) -- (2.75,0.45);

  \node[block, minimum width=1.95cm] (A2) at (5.45,0) {};
  \node[above=3pt of A2, font=\small, align=center, inner sep=1pt] {$A_2$\\[-1pt] {\footnotesize two components}};
  \node[comp, minimum width=1.42cm, minimum height=0.68cm] (D1) at (5.45, 0.56) {};
  \node[comp, minimum width=1.42cm, minimum height=0.68cm] (D2) at (5.45,-0.56) {};
  \fill[blue!60!black] (5.05,0.52) circle (2pt) (5.58,0.52) circle (2pt) (5.05,-0.60) circle (2pt) (5.58,-0.60) circle (2pt);
  \draw[blue!60!black, thick] (5.05,0.52) -- (5.58,0.52) (5.05,-0.60) -- (5.58,-0.60);

  \node[block] (A3) at (8.55,0) {};
  \node[above=3pt of A3, font=\small, align=center, inner sep=1pt] {$A_3$\\[-1pt] {\footnotesize skipped}};
  \fill[blue!60!black] (8.25,0.32) circle (2pt) (8.85,0.32) circle (2pt) (8.55,-0.40) circle (2pt);
  \draw[blue!60!black, thick] (8.25,0.32) -- (8.85,0.32) (8.25,0.32) -- (8.55,-0.40);

  \node[ep] (A4) at (10.95,0) {$t$};
  \node[above=6pt of A4, font=\small] {$A_4$};

  \foreach \x in {1.12, 3.88, 7.05, 9.80} {
    \draw[cutline] (\x,-1.55) -- (\x,1.90);
  }

  \draw[orange!85!black, very thick] (A0.east) to[bend left=12] (2.05,0.45);
  \draw[orange!85!black, very thick] (2.75,0.45) to[bend left=12] (5.05,0.52);
  \draw[orange!85!black, very thick] (5.58,-0.60) .. controls (6.7,-1.75) and (9.6,-1.75) .. node[below=2pt, font=\footnotesize, black] {skips $A_3$} (A4.south);
  \draw[orange!85!black, very thick, densely dotted] (5.58,0.52) -- (5.05,-0.60);
  \draw[orange!85!black, very thick, densely dotted] (8.85,0.32) -- (8.55,-0.40);

  \node[font=\footnotesize] at (5.48,-2.7) {%
    \begin{tabular}{@{}l@{\hspace{2.5em}}l@{}}
    \tikz{\draw[blue!60!black, thick] (0,0)--(0.55,0);} forest $F$ (kept tree edges) &
    \tikz{\draw[orange!85!black, very thick] (0,0)--(0.55,0);} edges of $J$ between blocks\\[2pt]
    \tikz{\draw[cutline] (0,0)--(0.55,0);} boundary cuts &
    \tikz{\draw[orange!85!black, very thick, densely dotted] (0,0)--(0.55,0);} edges of $J$ inside blocks
    \end{tabular}%
  };
\end{tikzpicture}
\caption{Blocks $A_0, \dots, A_4$ cut out by the boundary cuts. Inside each block, the forest $F$ of kept tree edges has at most two components. The parity correction $J$ crosses every boundary cut exactly once, so its edges between blocks form a path from $s$ to $t$ once each block is contracted to a single vertex; here this path visits $A_1$ and $A_2$ and skips $A_3$. In $A_2$, an edge of $J$ inside the block joins the two components of $F$. In $A_3$, the edge of $J$ inside the block closes a cycle: all degrees there are even, but $A_3$ still has to be reconnected.}\label{fig:blocks}
\end{figure}

We change how the forest and the parity correction are constructed and analyzed, in three ways. First, call a narrow cut whose raised value is exactly $2$ a \emph{boundary cut}; a cut of $x$-value at least $2$ is never a boundary cut, even if its raised value is exactly $2$. The sides containing $s$ of the boundary cuts form a \emph{chain}: of any two of them, one contains the other. So the boundary cuts divide the vertices into \emph{blocks}, ordered from $s$ to $t$. As An, Kleinberg, and Shmoys~\cite{AnKleinbergShmoys2015} do, we write $x$ as a convex combination of spanning trees and sample a tree from it, and we drop every tree edge that crosses a boundary cut, however many tree edges cross it. We choose the convex combination so that the remaining forest has at most two components inside each block; in general, $x$ does not allow a single component. Second, we also sample the parity correction, using each edge with probability at most half of its value in the raised vector, as the integrality of the $Q$-join polyhedron allows. It then crosses each boundary cut exactly once, so its edges between blocks form a path from $s$ to $t$ once each block is contracted to a single vertex; this path reconnects the blocks it visits (\Cref{fig:blocks}). An edge of this path may still skip blocks, but a skip needs no separate payment: it only lowers the probability that the path visits the skipped blocks, which we account for exactly. Third, we raise $x$ greedily, so that $u$ is supported on a minimum spanning tree of the graph obtained by contracting each block, and we measure the reconnection cost block by block along that minimum spanning tree.

With these three changes, the visits save, on average, exactly enough to offset the extra cost of raising $x$. The remaining difficulty is a block in which the forest has two components: a visit may reconnect only one of the two components, and a strengthened cycle decomposition lets the parity correction reach the other component often enough.

\subsection{Related Work}\label{sec:related}

For the classical (tour) metric TSP, Christofides~\cite{Christofides1976} and independently Serdyukov~\cite{Serdyukov1978} gave a $3/2$-approximation algorithm, and Wolsey~\cite{Wolsey1980} and Shmoys and Williamson~\cite{ShmoysWilliamson1990} proved that its guarantee holds relative to the Held--Karp relaxation~\cite{HeldKarp1970}. Karlin, Klein, and Oveis Gharan broke the $3/2$ barrier for tour TSP, giving a $(3/2 - \varepsilon)$-approximation~\cite{KarlinKleinOveisGharan2023,KarlinKleinOveisGharan2024} and showing that the integrality gap of the Held--Karp relaxation for tours is strictly below $3/2$~\cite{KarlinKleinOveisGharan2022}.

For Path TSP, Hoogeveen~\cite{Hoogeveen1991} showed that the natural adaptation of Christofides' algorithm is a $5/3$-approximation algorithm, and that this ratio is tight. The bound $5/3$ also holds relative to~\eqref{eq:hk-lp}~\cite{AnKleinbergShmoys2015}, so Hoogeveen's algorithm gives an upper bound of $5/3$ on the integrality gap of~\eqref{eq:hk-lp}. An, Kleinberg, and Shmoys~\cite{AnKleinbergShmoys2015} broke the $5/3$ barrier with an upper bound of $\frac{1+\sqrt{5}}{2}$ relative to~\eqref{eq:hk-lp}, which initiated a sequence of improved upper bounds on the integrality gap of~\eqref{eq:hk-lp} down to $1.5273$ (\Cref{tab:history})~\cite{GottschalkVygen2018,Sebo2013,SeboVanZuylen2019,TraubVygen2019ORL,Vygen2016,Zhong2020}. Most of these LP-based algorithms are of Christofides type: they first construct a spanning tree and then correct vertex parities. Seb\H{o} and van Zuylen~\cite{SeboVanZuylen2019} introduced the scheme described in \Cref{sec:main-idea}. They use spanning trees that have exactly one edge in each cut of a family of narrow cuts, and drop these edges, which they call \emph{lonely edges}. Traub and Vygen~\cite{TraubVygen2019ORL} improved the analysis of their algorithm, and Zhong~\cite{Zhong2020} made a near-optimal choice of an auxiliary function in the analysis of Traub and Vygen.

\begin{table}[htbp]
\centering
\small
\setlength{\tabcolsep}{10pt}
\caption{Upper bounds on the integrality gap of the Held--Karp relaxation~\eqref{eq:hk-lp} for Path TSP.}\label{tab:history}
\smallskip
\begin{tabular}{@{}ll@{}}
\toprule
Reference & Upper bound \\
\midrule
Hoogeveen's algorithm~\cite{Hoogeveen1991,AnKleinbergShmoys2015} & $5/3$ \\
An, Kleinberg, and Shmoys~\cite{AnKleinbergShmoys2015} & $(1+\sqrt{5})/2$ \\
Seb\H{o}~\cite{Sebo2013} & $8/5$ \\
Vygen~\cite{Vygen2016} & $1.599$ \\
Gottschalk and Vygen~\cite{GottschalkVygen2018} & $1.566$ \\
Seb\H{o} and van Zuylen~\cite{SeboVanZuylen2019} & $3/2 + 1/34$ \\
Traub and Vygen~\cite{TraubVygen2019ORL} & $1.5284$ \\
Zhong~\cite{Zhong2020} & $1.5273$ \\
This paper & $3/2$ (tight) \\
\bottomrule
\end{tabular}
\end{table}

Comparing directly against $\OPT$ rather than~\eqref{eq:hk-lp}, Traub and Vygen~\cite{TraubVygen2019JACM} obtained a $(3/2 + \varepsilon)$-approximation, Zenklusen~\cite{Zenklusen2019} achieved a $3/2$-approximation, and Traub, Vygen, and Zenklusen~\cite{TraubVygenZenklusen2022} reduced Path TSP to tour TSP up to an additive $\varepsilon$, which combined with~\cite{KarlinKleinOveisGharan2023,KarlinKleinOveisGharan2024} yields a $(3/2 - \varepsilon')$-approximation. These algorithms are analyzed against $\OPT$, so the question whether the integrality gap of~\eqref{eq:hk-lp} equals $3/2$ remained open~\cite{TraubVygen2019JACM,TraubVygen2025,Zenklusen2019}.

\subsection{Overview of the Proof}\label{sec:overview}

\paragraph{The cost bound.}
We now make the main idea precise; each paragraph below expands one step of \Cref{sec:main-idea}. Every feasible solution $x$ of~\eqref{eq:hk-lp} lies in the spanning tree polytope (\Cref{lem:spanning-tree}), so we can sample a random spanning tree $T$ that contains each edge $e$ with probability $x_e$. The narrow cuts all separate $s$ from $t$, and their sides containing $s$ form a chain~\cite{AnKleinbergShmoys2015}. We add a vector $u \ge 0$ to $x$ so that $y := x + u$ has value at least $2$ on every cut (\Cref{sec:augmentation}); as in Wolsey's argument, $y/2$ then bounds the cost of a parity correction for every $Q$. The boundary cuts are the narrow cuts with $y$-value exactly $2$. Ordered by their sides containing $s$, they cut $V$ into blocks $A_0 = \{s\}, A_1, \dots, A_k = \{t\}$, ordered from $s$ to $t$: each block consists of the vertices between two consecutive boundary cuts (\Cref{fig:blocks}). We keep the forest $F$ of tree edges inside blocks, drop the tree edges between blocks, add a parity correction $J$ for $F$, and connect the multigraph formed by $F$ and $J$ with two copies of a cheapest connecting forest $B$. Doubling $B$ keeps the odd-degree vertices equal to $\{s, t\}$, so shortcutting an Eulerian trail from $s$ to $t$ yields a path with the same endpoints that visits every vertex exactly once and costs at most $c(F) + c(J) + 2c(B)$. Writing $I$ and $O$ for the sets of edges inside and between blocks, and $c^\top x|_{E'} := \sum_{e \in E'} c_e x_e$, we prove
\begin{subequations}\label{eq:budget-decomp}
\begin{align}
\E[c(F)] &= c^\top x|_I, \label{eq:budget-F}\\
\E[c(J)] &\le \tfrac{1}{2}\big(c^\top x + c^\top u\big), \label{eq:budget-J}\\
2\,\E[c(B)] &\le c^\top x|_O - \tfrac{1}{2} c^\top u. \label{eq:budget-B}
\end{align}
\end{subequations}
The terms $\pm\frac{1}{2} c^\top u$ cancel, and \eqref{eq:budget-F}--\eqref{eq:budget-B} add up to $\frac{3}{2} c^\top x$.

For~\eqref{eq:budget-B}, let $\kappa(H)$ denote the minimum cost of a forest whose addition makes $(V, H)$ connected, so that $c(B) = \kappa(F \cup J)$. The dropped tree edges reconnect $F$, so $\E[\kappa(F)] \le c^\top x|_O$, and it suffices to show that adding $J$ lowers the reconnection cost enough:
\begin{equation}\label{eq:intro-reconn}
2\,\E[\kappa(F \cup J)] \le \E[\kappa(F)] - \tfrac{1}{2} c^\top u.
\end{equation}
In particular, in expectation, the doubled reconnection costs at least $\frac{1}{2} c^\top u$ less than the dropped tree edges. The rest of this overview explains why~\eqref{eq:intro-reconn} holds.

\paragraph{The parity correction crosses each boundary cut once.}
Since $F$ has no edge across a boundary cut and every boundary cut separates $s$ from $t$, every parity correction for $F$ crosses each boundary cut an odd number of times. If it uses each edge $e$ with probability at most $y_e/2$, it crosses a boundary cut at most once in expectation, because the cut has $y$-value exactly $2$. Hence it crosses every boundary cut exactly once (\Cref{sec:gluing}). Consequently, the edges of $J$ between blocks lead from $s$ to $t$ block by block, possibly skipping blocks: once each block is contracted to a single vertex, they form a path from $s$ to $t$. A parity argument shows that all of these edges lie in the component of $s$ and $t$ in the multigraph formed by $F$ and $J$ (\Cref{lem:J1-structure}). An edge that skips blocks does not reconnect the blocks it skips, so what matters is which blocks $J$ \emph{visits}, that is, which blocks contain an endpoint of one of these edges. A block other than $A_0$ is visited with probability exactly half of the total $y$-value of the edges entering the block from the blocks before it, that is, from the blocks closer to $s$. For a block $A$ other than $A_0$ and $A_k$, twice the probability that $J$ visits $A$ equals
\[
\E\big[\text{number of components of $F$ inside $A$}\big] + \tfrac{1}{2}\, u(\delta(A))
\]
(\Cref{sec:augmentation,sec:trees}). So, up to a factor of two, $J$ visits each block as often as the block has components, with a surplus that comes from the values of $u$ on the edges leaving the block.

\paragraph{Per-block accounting.}
To see why this surplus is exactly what we need, run Kruskal's algorithm on the graph obtained by contracting the blocks, and root the resulting minimum spanning tree, the \emph{block-level MST}, at the block $A_0 = \{s\}$. For each block $A \ne A_0$, the \emph{parent edge} of $A$ is the first edge of the unique path from $A$ to $A_0$ in this tree, its other end is the \emph{parent} of $A$, and $p_A$ is the cost of the parent edge.

To reconnect $F$, run Kruskal's algorithm starting from $F$; the edges it adds form a cheapest connecting forest. We distribute their cost over the components of $F$. Order the components so that $\{s\}$ comes first, every block comes after its parent, and within each nonroot block the component containing the endpoint of the parent edge comes first; represent each group of components merged so far by its earliest component. When an added edge merges two groups, its cost is charged to the later of the two representatives, which then stops representing a group. Thus every component other than $\{s\}$ is charged exactly once, and the charges add up to the cost of reconnecting $F$. The component in $A$ that contains the endpoint of the parent edge is charged exactly $p_A$: by the cut property of minimum spanning trees, no edge cheaper than the parent edge leaves the part of the tree below $A$, so this component keeps representing its group until the parent edge joins it to the parent. The other component, if present, is charged some amount of its own (\Cref{sec:charging} and \Cref{fig:block-mst}).

Suppose for a moment that every component of $F$ inside $A$ is charged $p_A$. A visit to $A$ attaches a component of $A$ to the component of $s$ and saves $p_A$; since $B$ is doubled, this saving counts twice. Hence a block $A$ other than $A_0$ and $A_k$ contributes about
\[
p_A \cdot \Big(\E\big[\text{number of components of $F$ inside $A$}\big] - 2\, \P\big[J \text{ visits } A\big]\Big) \;=\; -\tfrac{1}{2}\, p_A\, u(\delta(A))
\]
to $2\,\E[\kappa(F \cup J)] - \E[\kappa(F)]$. It remains to see that the blocks together save at least $\frac{1}{2} c^\top u$. This is where the order in which we raise the narrow cuts matters. We raise the narrow cuts greedily, from the most expensive edge to the cheapest, so that every edge $e$ with $u_e > 0$ is the cheapest edge of some boundary cut. A boundary cut is also a cut of the graph obtained by contracting the blocks, and Kruskal's algorithm keeps the cheapest edge of every cut: when this edge is processed, no earlier edge has joined the two sides of the cut. So $e$ belongs to the block-level MST, where it joins one of its two end blocks $A$ to the parent of $A$, so $c_e = p_A$ (\Cref{lem:block-mst}).

\paragraph{Making the accounting exact.}
Two issues remain. The first is the number of components. On average the LP pays for at most two components of $F$ inside each block, but individual outcomes could have more, and the per-block accounting above can afford only one extra component. Using matroid intersection, we sample trees for which $F$ has at most two components inside every block in every outcome (\Cref{sec:trees}). We call a block with two components \emph{split}.

The second issue concerns split blocks. In a split block $A$, a visit pays only $p_A$, while the component that does not contain the endpoint of the parent edge may be charged more than $p_A$. Because $B$ is doubled, this excess is paid for if $J$ also contains an edge leaving this component with probability at least $1/2$. Inside a block, $J$ is a parity correction that uses each edge $e$ with probability at most $y_e/2$, and the question is whether this constraint leaves room for such a guarantee.

\paragraph{The Cut-Crossing Lemma.}
We show that it does. The Cut-Crossing Lemma (\Cref{lem:cut-crossing}) states that if $y \in [0,1]^E$ has value at least $2$ on every cut, then for every even set $Q$ and every cut, there is a distribution over $Q$-joins that uses each edge $e$ with probability at most $y_e/2$ and crosses the cut, that is, contains one of its edges, with probability at least $1/2$.

Before applying the lemma, we split each edge $e$ with $y_e > 1$ into two parallel copies carrying values $x_e$ and $u_e$, both at most $1$ (\Cref{sec:gluing}). We then apply the lemma separately to each block $A_i$ with $1 \le i < k$, after contracting the blocks before it into one vertex and the blocks after it into another. For a split block, we use the cut that $J$ must cross to pay for the excess above, the one formed by the edges leaving the component that does not contain the endpoint of the parent edge; since every block has at most two components (\Cref{sec:trees}), this is the only cut we need. Each application yields a random edge set that corrects the parity of $F$ inside the block and crosses each of the two boundary cuts of the block exactly once. The edge sets of neighboring blocks can be sampled so that they use the same edge of their shared boundary cut, and together they form the parity correction $J$ we need.

\paragraph{Why the Cut-Crossing Lemma holds.}
We work with two $Q$-joins at a time. If one of two $Q$-joins crosses the cut, then a uniformly random one of them crosses it with probability at least $1/2$. So it suffices to find a distribution over such pairs in which each edge $e$ is used at most $y_e$ times in expectation, counting both members of the pair. By LP duality, it suffices to show that for every cost vector $d \ge 0$, some pair whose union crosses the cut has total cost at most $d^\top y$.

Fix $d$, and let $J_0$ be a cheapest $Q$-join. As in Wolsey's argument, $d(J_0) \le \frac{1}{2} d^\top y$, so two copies of $J_0$ cost at most $d^\top y$ and leave a nonnegative budget of $d^\top y - 2d(J_0)$. If $J_0$ crosses the cut, two copies of $J_0$ suffice. Otherwise, we \emph{flip} a cycle $C$ in one copy, that is, we replace $J_0$ with the symmetric difference $J_0 \symdiff C$. Since every vertex has even degree in $C$, this is again a $Q$-join, and it crosses the cut whenever $C$ does. By the choice of $J_0$, no flip lowers the cost, and we need a cycle that crosses the cut and whose flip costs at most the budget. To find one, we write $y$ as two copies of $J_0$ plus a nonnegative combination of flips; with $\chi^H$ denoting the incidence vector of an edge set $H$,
\begin{equation}\label{eq:intro-flips}
y = 2\chi^{J_0} + \sum_C \mu_C \big(\chi^{J_0 \symdiff C} - \chi^{J_0}\big), \qquad \mu_C \ge 0,
\end{equation}
where $C$ ranges over cycles. Evaluating~\eqref{eq:intro-flips} under $d$ shows that the budget is the sum of the flip costs ${d(J_0 \symdiff C) - d(J_0)}$ weighted by the coefficients $\mu_C$. Seymour's theorem on cycle decompositions~\cite{Seymour1979} already provides such a representation (\Cref{sec:cut-crossing-proof}), but for such a representation we only know that the coefficients, summed over the edges of a cut, add up to at least $2$, and this sum counts a cycle once for each edge of the cut that it uses (\Cref{fig:multi-cross}). Then some cycles cross the cut, but each of them may have a flip cost above the budget. Our Cycle Decomposition Lemma (\Cref{lem:cycle-decomp}) provides a representation in which the cycles that cross the cut have total coefficient at least $1$, each counted once. Since all flip costs are nonnegative, the budget is then at least an average of the flip costs of the cycles that cross the cut, so some cycle $C$ that crosses the cut has flip cost at most the budget. Then $J_0 \symdiff C$ and $J_0$ form the pair we need: their union crosses the cut, and their total cost is $2d(J_0)$ plus the flip cost of $C$, which is at most $d^\top y$. Since such a pair exists for every $d \ge 0$, LP duality gives the distribution, and this proves the Cut-Crossing Lemma. The proof of the Cycle Decomposition Lemma (\Cref{sec:cycle-decomp}) combines induction on the number of vertices with an uncrossing and counting argument at extreme points.

\paragraph{From the analysis to an algorithm.}
The analysis is probabilistic, but the algorithm is deterministic. The final bound depends on the random tree only through an affine function of the tree, and, once the tree is fixed, on the random parity correction only through quantities that decompose along the blocks. So instead of sampling, a single weighted matroid intersection finds a tree at least as good as the average over the distribution of trees. For the parity correction, it suffices to search among those that cross each boundary cut exactly once, since the random one always does. Such a parity correction can be optimized block by block from $s$ to $t$, and \Cref{sec:algorithm} finds the best one by a shortest-path computation; it is at least as good as the average over the distribution of parity corrections. The distributions and the cycle decomposition appear only in the analysis; the algorithm never computes them.

\paragraph{Organization.}
\Cref{sec:prelim} collects notation and standard facts. \Cref{sec:augmentation} raises the narrow cuts and constructs the blocks and the block-level MST. \Cref{sec:trees} samples spanning trees with at most two components per block. \Cref{sec:gluing} constructs the parity correction from the Cut-Crossing Lemma (\Cref{lem:cut-crossing}). \Cref{sec:charging} carries out the reconnection accounting and proves the $\frac{3}{2} c^\top x$ bound (\Cref{thm:upper-bound}), which gives the upper bound in \Cref{thm:main}. \Cref{sec:algorithm} turns the analysis into a deterministic polynomial-time algorithm (\Cref{thm:alg}) and completes the proof of \Cref{thm:main}. \Cref{sec:cut-crossing-proof} proves the Cut-Crossing Lemma from the Cycle Decomposition Lemma (\Cref{lem:cycle-decomp}), which is proved in \Cref{sec:cycle-decomp}. \Cref{sec:conclusion} concludes the paper.

%======================================================================
\section{Preliminaries}\label{sec:prelim}
%======================================================================

\paragraph{Graphs and cuts.}
All graphs in this paper are finite, undirected, and loopless. Parallel edges are allowed; they arise when we contract vertex sets or split edges (\Cref{sec:augmentation,sec:gluing,sec:cut-crossing-proof,sec:cycle-decomp}). For a graph $G = (V, E)$, a vector $z \in \R^E$, and $B \subseteq E$, we write $z(B) := \sum_{e \in B} z_e$; for disjoint $U, W \subseteq V$, we write $E(U, W)$ for the set of edges between $U$ and $W$ and $z(U, W) := z(E(U, W))$. A \emph{cut} is an edge set $\delta(S)$ with $\emptyset \neq S \subsetneq V$; the sets $S$ and $V \setminus S$ are its \emph{sides}. An edge set $H$ \emph{crosses} a cut $\delta(S)$ if $H \cap \delta(S) \neq \emptyset$, and it crosses $\delta(S)$ exactly $m$ times if $|H \cap \delta(S)| = m$; an edge crosses $\delta(S)$ if it lies in $\delta(S)$. We denote the incidence vector of $B \subseteq E$ by $\chi^B \in \{0,1\}^E$, the support of $z \in \R^E$ by $\supp(z) := \{e \in E : z_e \neq 0\}$, and the indicator of an event or condition $\mathcal{E}$ by $\1[\mathcal{E}] \in \{0, 1\}$. For $z \in \R^E$ and $B \subseteq E$, let $z|_B \in \R^E$ agree with $z$ on $B$ and vanish elsewhere, so that $c^\top z|_B = \sum_{e \in B} c_e z_e$.

\paragraph{Parity.}
For an edge set or multiset $H$, $\odd(H) \subseteq V$ is the set of odd-degree vertices of $(V, H)$, and $\cc(V, H)$ is the number of connected components of $(V, H)$. For $A \subseteq V$, $H[A] := (A, H \cap E(A))$ is the subgraph of $(V,H)$ induced on $A$, and $\cc(H[A])$ is its number of components. We write $\symdiff$ for symmetric difference and $\uplusdot$ for multiset union. For an even-cardinality set $Q \subseteq V$, a \emph{$Q$-join} is an edge set $J \subseteq E$ with $\odd(J) = Q$. A $Q$-join exists whenever every connected component of $G$ contains an even number of vertices of $Q$, and if $J$ is a $Q$-join and $C$ is a cycle, then $J \symdiff C$ is again a $Q$-join.

\paragraph{Polyhedral facts.}
We use three standard results.
\begin{itemize}[itemsep=2pt]
\item \textbf{Spanning tree polytope} (Edmonds~\cite{Edmonds1970}; see also~\cite{TraubVygen2025}): the convex hull of incidence vectors of spanning trees of $G = (V, E)$ is $\{x \in \R_{\ge 0}^E : x(E) = |V| - 1,\; x(E(S)) \le |S| - 1 \;\forall\, \emptyset \neq S \subseteq V\}$.
\item \textbf{Matroid intersection} (Edmonds~\cite{Edmonds1970}; see also Schrijver~\cite{Schrijver2003}): for any two matroids $M_1, M_2$ on the same ground set $E$, the intersection $P(M_1) \cap P(M_2)$ of their independent set polytopes is integral, and a minimum-weight maximum-cardinality common independent set can be found in polynomial time using independence oracles.
\item \textbf{$Q$-join polyhedron} (Edmonds and Johnson~\cite{EdmondsJohnson1973}; see also~\cite{TraubVygen2025}): for any graph $G = (V, E)$, any $Q \subseteq V$ for which a $Q$-join exists, and $d \in \R_{\ge 0}^E$, the minimum $d$-cost of a $Q$-join equals $\min \{ d^\top z : z \in \R_{\ge 0}^E,\; z(\delta(S)) \ge 1 \;\forall\, S \subseteq V \text{ with } |S \cap Q| \text{ odd}\}$.
\end{itemize}

\begin{lemma}[see, e.g.,~\cite{AnKleinbergShmoys2015,TraubVygen2019JACM}]\label{lem:spanning-tree}
Every feasible solution $x$ to~\eqref{eq:hk-lp} belongs to the spanning tree polytope of $G = (V, E)$. In particular, $0 \le x_e \le 1$ for all $e \in E$.
\end{lemma}

\paragraph{Kruskal's algorithm and connecting forests.}
Throughout, $\prec$ is a fixed strict total order on $E$ that refines nondecreasing cost: $e \prec f$ implies $c_e \le c_f$. For a nonempty edge set $H$, $\min_\prec H$ denotes its $\prec$-minimum edge. Kruskal's algorithm~\cite{Kruskal1956} processes the edges in the order $\prec$ and keeps an edge if it joins two different components of the edges kept so far. We use two standard facts.
\begin{enumerate}[label=(K\arabic*),leftmargin=*,itemsep=2pt]
\item\label{K:cut} \textbf{Cut property.} Let $T^*$ be the spanning tree computed by Kruskal's algorithm on a connected multigraph. If $e$ is the $\prec$-minimum edge of some cut, then $e \in T^*$. Conversely, for every $e \in T^*$, every edge of the cut between the two components of $T^* - e$ has cost at least $c_e$.
\item\label{K:integral} \textbf{Connecting forests.} For $H \subseteq E$, let $\kappa(H)$ be the minimum cost of an edge set $B \subseteq E$ such that $(V, H \cup B)$ is connected. Running Kruskal's algorithm starting from $(V, H)$ produces an optimal $B$. Once it has processed all edges of cost less than $h$, the components of the current graph are those of $(V, E_{<h} \cup H)$, where $E_{<h} := \{e \in E : c_e < h\}$, and exactly $\cc(V, E_{<h} \cup H) - 1$ edges of $B$ remain to be added, each of cost at least $h$. Integrating over $h$ gives
\begin{equation}\label{eq:kruskal-integral}
\kappa(H) = \int_0^\infty \big(\cc(V, E_{<h} \cup H) - 1\big)\,dh.
\end{equation}
\end{enumerate}

%======================================================================
\section{Raising Narrow Cuts, Blocks, and the Block-Level MST}\label{sec:augmentation}
%======================================================================

Fix a complete graph $G = (V, E)$, metric edge costs $c \colon E \to \R_{\ge 0}$, distinct endpoints $s, t \in V$, and a feasible solution $x$ to~\eqref{eq:hk-lp}. If $n = 2$, the unique edge $st$ has $x_{st} = 1$, and the path $st$ costs $c^\top x$. We assume $n \ge 3$ throughout \Cref{sec:augmentation,sec:trees,sec:gluing,sec:charging,sec:algorithm}.

\subsection{Narrow Cuts and Greedy Raising}

A cut $\delta(S)$ is \emph{narrow} if $x(\delta(S)) < 2$. By the constraints of~\eqref{eq:hk-lp}, every narrow cut separates $s$ from $t$, and we always write it as $\delta(S)$ with $s \in S$ and $t \notin S$. Let $\cN$ be the set of these sides $S$.

\begin{lemma}[An, Kleinberg, and Shmoys~\cite{AnKleinbergShmoys2015}]\label{lem:narrow-chain}
The family $\cN$ is a chain under inclusion. In particular, $|\cN| \le n - 1$.
\end{lemma}

We want to add a vector $u \ge 0$ to $x$ so that $y := x + u$ has value at least $2$ on every cut. We also want every edge with $u_e > 0$ to be the cheapest edge of a narrow cut that ends up with $y$-value exactly $2$; this will place the support of $u$ inside a minimum spanning tree (\Cref{lem:block-mst}). A greedy rule achieves both. We process the edges in reverse $\prec$-order, from the most expensive edge to the cheapest, and when we reach $e$ we raise $u_e$ just enough to bring every narrow cut whose cheapest edge is $e$ to value at least $2$:
\begin{equation}\label{eq:u-def}
u_e := \max\Big(\{0\} \cup \Big\{ 2 - x(\delta(S)) - u\big(\delta(S) \setminus \{e\}\big) : S \in \cN,\; e = \min\nolimits_{\prec} \delta(S) \Big\}\Big).
\end{equation}
If $e = \min_\prec \delta(S)$, every other edge of $\delta(S)$ comes after $e$ in $\prec$ and has already been processed, so the right-hand side of~\eqref{eq:u-def} involves only coordinates that are already determined.

\begin{lemma}\label{lem:u-properties}
The vectors $u$ and $y = x + u$ satisfy:
\begin{enumerate}[label=\textup{(\roman*)},itemsep=1pt]
\item $0 \le u_e \le 1$ for all $e \in E$, and $y(\delta(S)) \ge 2$ for every cut $\delta(S)$.
\item Whenever $u_e > 0$, there is a \emph{witness} $S_e \in \cN$ such that
\begin{equation}\label{eq:witness-cut}
y(\delta(S_e)) = 2 \qquad \text{and} \qquad e = \min\nolimits_{\prec} \delta(S_e).
\end{equation}
\item Both endpoint cuts have $y$-value exactly $2$: $y(\delta(s)) = y(\delta(t)) = 2$.
\end{enumerate}
\end{lemma}

\begin{proof}
(i) Since $u \ge 0$ and $2 - x(\delta(S)) \le 1$ for every $S \in \cN$,~\eqref{eq:u-def} yields $0 \le u_e \le 1$. A cut that is not narrow satisfies $y(\delta(S)) \ge x(\delta(S)) \ge 2$. For $S \in \cN$, let $e := \min_\prec \delta(S)$; right after $e$ is processed, $u(\delta(S)) \ge 2 - x(\delta(S))$, and $u$ never decreases afterwards, so $y(\delta(S)) \ge 2$.

(ii) If $u_e > 0$, some $S_e \in \cN$ with $e = \min_\prec \delta(S_e)$ attains the maximum in~\eqref{eq:u-def}, so $u(\delta(S_e)) = 2 - x(\delta(S_e))$ right after $e$ is processed. The edges processed after $e$ precede $e$ in $\prec$ and therefore do not lie in $\delta(S_e)$, so this equality persists and $y(\delta(S_e)) = 2$ at termination.

(iii) Since $x(\delta(s)) = 1$, we have $\{s\} \in \cN$, and $u(\delta(s)) \ge 1$ by~(i). Let $E_s := \{e \in \delta(s) : u_e > 0\}$, which is nonempty. Each $e = \{s, v_e\} \in E_s$ has a witness $S_e$ with $s \in S_e$ and $v_e \notin S_e$. By \Cref{lem:narrow-chain}, the witnesses $\{S_e : e \in E_s\}$ form a chain; let $S_{e^*}$ be an inclusion-minimal one. Every $e = \{s, v_e\} \in E_s$ satisfies $s \in S_{e^*} \subseteq S_e$ and $v_e \notin S_e$, so $e \in \delta(S_{e^*})$. Thus
\[
u(\delta(s)) = \sum_{e \in E_s} u_e \le u(\delta(S_{e^*})) = 2 - x(\delta(S_{e^*})) \le 1,
\]
which gives $u(\delta(s)) = 1$ and $y(\delta(s)) = 2$. The argument for $\delta(t)$ is symmetric, taking an inclusion-maximal witness among the edges $e \in \delta(t)$ with $u_e > 0$.
\end{proof}

\subsection{Blocks}

We call a narrow cut $\delta(S)$ a \emph{boundary cut} if $y(\delta(S)) = 2$. By \Cref{lem:narrow-chain} and \Cref{lem:u-properties}(iii), the sides containing $s$ of the boundary cuts form a chain that starts at $\{s\}$ and ends at $V \setminus \{t\}$:
\[
\{s\} = S_0 \subsetneq S_1 \subsetneq \cdots \subsetneq S_{k-1} = V \setminus \{t\},
\]
where $k \ge 2$ because $n \ge 3$, so the boundary cuts are $\delta(S_0), \dots, \delta(S_{k-1})$. Taking successive differences partitions $V$ into nonempty \emph{blocks}
\[
A_0 := \{s\}, \qquad A_i := S_i \setminus S_{i-1} \quad (1 \le i \le k - 1), \qquad A_k := \{t\},
\]
of which $A_0$ and $A_k$ are the \emph{endpoint blocks} and $A_1, \dots, A_{k-1}$ are the \emph{internal blocks}. We partition the edges into
\[
I := \bigcup_{i=0}^{k} E(A_i) \quad (\text{\emph{intra-block edges}}), \qquad O := E \setminus I \quad (\text{\emph{inter-block edges}}).
\]
Every witness cut $\delta(S_e)$ from \Cref{lem:u-properties}(ii) is a boundary cut, so every edge $e$ with $u_e > 0$ crosses a boundary cut and lies in $O$. Hence
\begin{equation}\label{eq:u-on-O}
u_e = 0 \quad \text{and} \quad y_e = x_e \le 1 \qquad \forall\, e \in I.
\end{equation}

For an internal block $A = A_i$, let $L := S_{i-1}$ and $R := V \setminus S_i$ be the unions of all blocks to the left and to the right of $A$, and set
\[
r_A := |A| - 1 - x(E(A)),
\]
which measures how far $x$ falls short of spanning $A$. Since $x(\delta(v)) = 2$ for every $v \in A$, we have $x(\delta(A)) = 2|A| - 2x(E(A)) = 2 + 2r_A$. Since $y(\delta(L)) = y(\delta(R)) = 2$, subtracting $y(L, R) \ge 0$ from both gives $y(L, A) = y(A, R) \le 2$, and therefore
\begin{equation}\label{eq:YA-balance}
Y_A := y(L, A) = y(A, R) = \frac{1}{2} y(\delta(A)) = 1 + r_A + \frac{u(\delta(A))}{2} \le 2.
\end{equation}
By \Cref{lem:spanning-tree} and $u \ge 0$, it follows that
\begin{equation}\label{eq:rA-bound}
0 \le r_A \le 1.
\end{equation}
For the endpoint blocks $A \in \{A_0, A_k\}$, we set $Y_A := 2$ and $r_A := 0$. For every block $A$, define
\[
\gamma_A := Y_A - 1 - r_A = \begin{cases}
u(\delta(A)) / 2 & \text{if } A \text{ is internal}, \\
1 & \text{if } A \in \{A_0, A_k\}.
\end{cases}
\]
These three quantities drive the analysis: $1 + r_A$ will be the expected number of components of $F$ inside $A$ (\Cref{lem:two-comp-trees}), $Y_A/2$ the probability that the parity correction visits $A$ (\Cref{prop:glued-J}), and $\gamma_A$ the surplus that pays for raising $x$ on the edges leaving $A$ (\Cref{lem:block-mst}).

\subsection{The Block-Level Minimum Spanning Tree}

Contract each block into a single vertex, deleting loops, to obtain the \emph{block multigraph} $\Gblk$, whose edge set is $O$. Let $\Tblk \subseteq O$ be the \emph{block-level MST}, the minimum spanning tree that Kruskal's algorithm computes on $\Gblk$ in the order $\prec$, rooted at $A_0 = \{s\}$. For each block $A \neq A_0$, let $e_A \in \Tblk$ be the \emph{parent edge} of $A$, the first edge of the unique path from $A$ to $A_0$ in $\Tblk$, let $\pi(A)$ be its other end, the \emph{parent} of $A$, and set $p_A := c_{e_A}$ (\Cref{fig:block-mst}). A visit of the parity correction to $A$ lowers the reconnection cost by at least $p_A$ (\Cref{sec:charging}). These objects depend only on $(G, c, x, u)$ and not on any of the random choices made later.

\begin{lemma}\label{lem:block-mst}
The support of $u$ satisfies $\supp(u) \subseteq \Tblk$, and hence
\begin{equation}\label{eq:block-mst-charge}
\sum_{i=1}^{k} p_{A_i} \gamma_{A_i} \ge \frac{1}{2} c^\top u.
\end{equation}
\end{lemma}

\begin{proof}
Let $e \in \supp(u)$. Its witness cut $\delta(S_e)$ is a boundary cut, so it contains no edge of $I$ and is also a cut of $\Gblk$; its $\prec$-minimum edge is $e$. By the cut property~\ref{K:cut}, $e \in \Tblk$.

Since $\Tblk$ is a tree rooted at $A_0$, the map $A \mapsto e_A$ is a bijection from $\{A_1, \dots, A_k\}$ to $\Tblk$, and $e_A \in \delta(A)$. For an internal block $A$, we have $\gamma_A = u(\delta(A))/2 \ge u_{e_A}/2$; for $A = A_k$, we have $\gamma_A = 1 \ge u_{e_A}/2$ by \Cref{lem:u-properties}(i). Hence $p_A \gamma_A \ge \frac{1}{2} c_{e_A} u_{e_A}$ for every $A \ne A_0$. Summing over $A_1, \dots, A_k$ and using $\supp(u) \subseteq \Tblk$ gives~\eqref{eq:block-mst-charge}.
\end{proof}

%======================================================================
\section{Spanning Trees with at Most Two Components per Block}\label{sec:trees}
%======================================================================

We sample a spanning tree $T$ with $\E[\chi^T] = x$ and, as in the scheme of Seb\H{o} and van Zuylen~\cite{SeboVanZuylen2019}, keep part of it as a forest, here the forest $F := T \cap I$ of its edges inside blocks. Inside a block $A$, the tree has $x(E(A)) = |A| - 1 - r_A$ edges on average, so $F[A]$ has $1 + r_A$ components on average. Our accounting can afford at most one extra component per block in every outcome. Since $r_A \le 1$ by~\eqref{eq:rA-bound}, this is possible.

\begin{lemma}\label{lem:two-comp-trees}
There is a distribution over spanning trees $T$ of $G$ such that $\E[\chi^T] = x$ and $\cc(T[A]) \le 2$ for every block $A$. Setting $F := T \cap I$, we have $\E[c(F)] = c^\top x|_I$ and
\begin{equation}\label{eq:expected-cc}
\E\big[\cc(F[A])\big] = |A| - x(E(A)) = 1 + r_A \qquad \forall\, A \in \{A_0, \dots, A_k\}.
\end{equation}
\end{lemma}

\begin{proof}
Let $\bar{x} := \chi^E - x \in [0, 1]^E$. Let $M_1$ be the cographic matroid of $G$, whose bases are the complements of spanning trees and whose rank is $\rank(M_1) = |E| - n + 1$. Let $M_2$ be the partition matroid on $E$ with parts $E(A_0), \dots, E(A_k), O$, where part $E(A_i)$ has capacity $|E(A_i)| - |A_i| + 2$ and part $O$ has capacity $|O|$. By \Cref{lem:spanning-tree}, $\bar{x}$ lies in the base polytope of $M_1$. By~\eqref{eq:rA-bound}, for every block $A_i$,
\[
0 \le \bar{x}(E(A_i)) = |E(A_i)| - x(E(A_i)) = |E(A_i)| - |A_i| + 1 + r_{A_i} \le |E(A_i)| - |A_i| + 2,
\]
so $\bar{x} \in P(M_2)$. Hence $\bar{x}$ belongs to the face $\{z \in P(M_1) \cap P(M_2) : z(E) = \rank(M_1)\}$ of $P(M_1) \cap P(M_2)$. By Edmonds' matroid intersection theorem~\cite{Edmonds1970,Schrijver2003}, this polytope, and hence its face, is integral, so $\bar{x}$ is a convex combination of $0$-$1$ vectors $\bar{x}^{(j)}$ on the face.

For each $j$, the set $T_j := E \setminus \supp(\bar{x}^{(j)})$ is a spanning tree of $G$ with $|T_j \cap E(A_i)| = |E(A_i)| - \bar{x}^{(j)}(E(A_i)) \ge |A_i| - 2$, so the forest $T_j[A_i]$ has at most $2$ components. Sampling $T = T_j$ with the coefficients of the convex combination yields $\E[\chi^T] = x$, hence $\E[c(F)] = c^\top x|_I$ and $\E[\cc(F[A])] = |A| - \E[|T \cap E(A)|] = 1 + r_A$.
\end{proof}

We identify a connected component with its vertex set. Let $T$ be any spanning tree such that $\cc(T[A]) \le 2$ for every block $A$, for example an outcome of \Cref{lem:two-comp-trees}, and let $F := T \cap I$. A block $A$ is \emph{split} if $F[A]$ has two components; endpoint blocks are never split. We name the components of $F[A]$ using the fixed tree $\Tblk$; in \Cref{sec:charging}, $A^0$ will be charged exactly $p_A$ if $A \neq A_0$. If $A$ is unsplit, $A^0 := A$ is its single component. If $A$ is split, $A^0$ is the component of $F[A]$ containing the endpoint in $A$ of the parent edge $e_A$, and $A^1$ is the other one.

%======================================================================
\section{Parity Correction Across Boundary Cuts}\label{sec:gluing}
%======================================================================

Fix any spanning tree $T$ such that $\cc(T[A]) \le 2$ for every block $A$, let $F := T \cap I$, and let
\[
Q := \odd(F) \symdiff \{s, t\},
\]
which has even size. A $Q$-join $J$ is exactly a parity correction for $F$: the multigraph $(V, F \uplusdot J)$ has odd-degree vertices $s$ and $t$. We construct a random $Q$-join with three properties: it uses each edge $e$ with probability at most $y_e/2$, it crosses every boundary cut exactly once, and for every split block $A$ it crosses $\delta(A^1)$ with probability at least $1/2$. The tool is the following lemma, proved in \Cref{sec:cut-crossing-proof}.

\begin{lemma}[Cut-Crossing Lemma]\label{lem:cut-crossing}
Let $G = (V, E)$ be a loopless multigraph, let $Q \subseteq V$ have even cardinality, and let $y \in [0, 1]^E$ satisfy $y(\delta(S)) \ge 2$ for every $\emptyset \neq S \subsetneq V$. Then for every nonempty proper subset $U \subsetneq V$, there is a distribution over $Q$-joins $J \subseteq E$ such that
\begin{equation}\label{eq:cut-crossing}
\E[\chi^J] \le \frac{y}{2} \qquad \text{and} \qquad \P\big[J \cap \delta(U) \neq \emptyset\big] \ge \frac{1}{2}.
\end{equation}
\end{lemma}

\subsection{Why Crossing Each Boundary Cut Once Helps}

Let $\cJ_1$ be the set of $Q$-joins $J \subseteq E$ that cross every boundary cut exactly once. We say that $J$ \emph{visits} a block $A$ if some inter-block edge of $J$ has an endpoint in $A$; a block that an inter-block edge of $J$ merely skips is not visited. The next lemma shows that the inter-block edges of a join in $\cJ_1$ form a path from $s$ to $t$ once each block is contracted to a single vertex, and that they all lie in the component of $s$ in $(V, F \uplusdot J)$ (\Cref{fig:blocks}).

\begin{lemma}\label{lem:J1-structure}
Let $J \in \cJ_1$, and for $0 \le i \le k-1$ let $g_i$ be the unique edge of $J$ in $\delta(S_i)$.
\begin{enumerate}[label=\textup{(\alph*)},itemsep=1pt]
\item Every inter-block edge of $J$ is one of $g_0, \dots, g_{k-1}$, and all of these edges, together with $s$ and $t$, lie in one connected component of $(V, F \uplusdot J)$.
\item There are indices $0 = j_0 < j_1 < \cdots < j_\ell = k$ such that the distinct edges among $g_0, \dots, g_{k-1}$ join $A_{j_0}$ to $A_{j_1}$, $A_{j_1}$ to $A_{j_2}$, \dots, $A_{j_{\ell-1}}$ to $A_{j_\ell}$. In particular, $J$ visits exactly the blocks $A_{j_0}, \dots, A_{j_\ell}$.
\item For $1 \le i \le k - 1$, the block $A_i$ is visited if and only if $g_{i-1}$ has an endpoint in $A_i$. In that case $g_{i-1} \neq g_i$, and both have an endpoint in $A_i$; otherwise $g_{i-1} = g_i$.
\end{enumerate}
\end{lemma}

\begin{proof}
(a) An inter-block edge joining $A_j$ and $A_{j'}$ with $j < j'$ crosses $\delta(S_j)$, so it equals $g_j$. Since $\odd(F \uplusdot J) = \odd(F) \symdiff Q = \{s, t\}$ and every connected component has an even number of odd-degree vertices, $s$ and $t$ lie in the same component of $(V, F \uplusdot J)$, which therefore contains a path from $s$ to $t$. This path crosses every boundary cut $\delta(S_i)$. Since $F \subseteq I$ does not cross $\delta(S_i)$ and $J \cap \delta(S_i) = \{g_i\}$, the path contains $g_i$ for every $i$, so all of $g_0, \dots, g_{k-1}$ lie in the component of $s$ and $t$.

(b) Let $A_{j_1}$ be the block containing the endpoint of $g_0$ other than $s$. Then $g_0$ crosses $\delta(S_0), \dots, \delta(S_{j_1 - 1})$, so $g_0 = g_1 = \dots = g_{j_1 - 1}$. If $j_1 < k$, then $g_{j_1} \neq g_0$, and $g_{j_1}$ has no endpoint in $S_{j_1 - 1}$, since otherwise it would be a second edge of $J$ in $\delta(S_{j_1 - 1})$. So $g_{j_1}$ joins $A_{j_1}$ to some $A_{j_2}$ with $j_2 > j_1$. Repeating this argument until we reach $A_k$ proves~(b).

(c) This follows from~(b): if $i = j_r$, then $g_{i-1}$ is the edge from $A_{j_{r-1}}$ to $A_{j_r}$ and $g_i$ is the edge from $A_{j_r}$ to $A_{j_{r+1}}$; if $j_r < i < j_{r+1}$, then $g_{i-1} = g_i$ is the edge from $A_{j_r}$ to $A_{j_{r+1}}$, which has no endpoint in $A_i$.
\end{proof}

\subsection{Local Joins Inside Blocks}

\Cref{lem:cut-crossing} requires $y_e \le 1$ for every edge $e$, while an inter-block edge may have $y_e = x_e + u_e > 1$. Let $\tilde{G} = (V, \tilde{E})$ be obtained from $G$ by replacing each edge $e$ with $y_e > 1$ by two parallel copies of cost $c_e$ with $y$-values $x_e$ and $u_e$, both at most $1$. By~\eqref{eq:u-on-O}, this never affects intra-block edges, and $|\tilde{E}| \le 2|E|$. We write $y$ also for the resulting vector on $\tilde{G}$, call the copies of inter-block edges inter-block as well, and note that every cut of $\tilde{G}$ has the same $y$-value as the corresponding cut of $G$.

For an internal block $A = A_i$, let $G_A$ be the multigraph obtained from $\tilde{G}$ by contracting $L = S_{i-1}$ into a vertex $s_A$ and $R = V \setminus S_i$ into a vertex $t_A$, deleting loops. Its edges are the edges of $\tilde{G}$ inside $A$, the edges between $A$ and $L \cup R$, and the edges between $L$ and $R$, which skip $A$. Every cut of $G_A$ corresponds to a cut of $\tilde{G}$ with the same $y$-value, so $y$ has value at least $2$ on every cut of $G_A$. Let $Q_A := (Q \cap A) \cup \{s_A, t_A\}$. Since $F \subseteq I$, we have $Q \cap A = \odd(F \cap E(A))$, which has even size, and so does $Q_A$. Let $U := A^1$ if $A$ is split, and $U := \{s_A\}$ otherwise. Applying \Cref{lem:cut-crossing} to $(G_A, Q_A, y, U)$ gives a random $Q_A$-join $J_A$ of $G_A$, which we call the \emph{local join} of $A$.

The cut $\delta_{G_A}(s_A)$ consists of the edges of $\tilde{G}$ in $\delta(S_{i-1})$. Since $s_A \in Q_A$, every outcome $J_A$ crosses it at least once. On the other hand, $y(\delta(S_{i-1})) = 2$, so~\eqref{eq:cut-crossing} gives
\[
1 \le \E\big[|J_A \cap \delta(S_{i-1})|\big] = \sum_{\tilde{e} \in \delta(S_{i-1})} \P[\tilde{e} \in J_A] \le \sum_{\tilde{e} \in \delta(S_{i-1})} \frac{y_{\tilde{e}}}{2} = 1.
\]
Equality must hold throughout. Hence $J_A$ crosses $\delta(S_{i-1})$ exactly once in every outcome; we call its unique edge in $\delta(S_{i-1})$ its \emph{crossing edge} there. Every edge $\tilde{e} \in \delta(S_{i-1})$ is the crossing edge with probability exactly $y_{\tilde{e}}/2$. The same holds for $\delta(S_i)$ at $t_A$.

\subsection{Gluing Along Boundary Cuts}

The local joins $J_{A_i}$ and $J_{A_{i+1}}$ both cross $\delta(S_i)$ exactly once, and their crossing edges have the same distribution: each $\tilde{e} \in \delta(S_i)$ is chosen with probability $y_{\tilde{e}}/2$. We therefore couple $J_{A_1}, \dots, J_{A_{k-1}}$ sequentially. Sample $J_{A_1}$; for $i = 1, \dots, k - 2$, given the edge $\tilde{e}_i$ in which $J_{A_i}$ crosses $\delta(S_i)$, sample $J_{A_{i+1}}$ conditioned on crossing $\delta(S_i)$ in $\tilde{e}_i$. By induction, every $J_{A_i}$ keeps its distribution.

The coupled joins agree on every inter-block edge $\tilde{e}$. The internal blocks $A_i$ whose graph $G_{A_i}$ contains $\tilde{e}$ form a consecutive range. If both $G_{A_i}$ and $G_{A_{i+1}}$ contain $\tilde{e}$, then $\tilde{e} \in \delta(S_i)$, and since each of $J_{A_i}$ and $J_{A_{i+1}}$ contains exactly one edge of $\delta(S_i)$, the coupling gives
\[
\tilde{e} \in J_{A_i} \iff \tilde{e} = \tilde{e}_i \iff \tilde{e} \in J_{A_{i+1}}.
\]
So the decision whether to use $\tilde{e}$ is the same in all local joins that see $\tilde{e}$. Let $J := \bigcup_{i=1}^{k-1} J_{A_i} \subseteq \tilde{E}$, counting each shared inter-block edge once.

\begin{proposition}\label{prop:glued-J}
Conditioned on $F$, the random edge set $J$ satisfies:
\begin{enumerate}[label=\textup{(\roman*)},itemsep=1pt]
\item $J$ contains at most one copy of each edge of $G$, and as an edge set of $G$ it belongs to $\cJ_1$, with the same cost. In parts~\textup{(ii)--(iv)}, we regard $J$ as an edge set of $G$ and $y$ as the original vector $x + u$.
\item $\E[\chi^J \mid F] \le y/2$, and hence $\E[c(J) \mid F] \le \frac{1}{2}(c^\top x + c^\top u)$.
\item For every split block $A$,
\begin{equation}\label{eq:hit-split}
\P\big[J \cap \delta(A^1) \neq \emptyset \mid F\big] \ge \frac{1}{2}.
\end{equation}
\item For every block $A$,
\begin{equation}\label{eq:visit-prob}
\P\big[J \text{ visits } A \mid F\big] = \frac{Y_A}{2}.
\end{equation}
\end{enumerate}
\end{proposition}

\begin{proof}
(i) For $v \in A_i$ with $1 \le i \le k - 1$, the edges of $J$ at $v$ are exactly the edges of $J_{A_i}$ at $v$, so $\deg_J(v)$ is odd if and only if $v \in Q \cap A_i$. At the endpoints, $\deg_J(s) = |J_{A_1} \cap \delta(S_0)| = 1$ and $\deg_J(t) = |J_{A_{k-1}} \cap \delta(S_{k-1})| = 1$, matching $s, t \in Q$. Thus $\odd(J) = Q$, and $J$ crosses every boundary cut exactly once. An intra-block edge has a single copy by~\eqref{eq:u-on-O}, and both copies of an inter-block edge cross a common boundary cut, which $J$ crosses only once.

(ii) An intra-block edge $e$ of $A_i$ lies in $J$ exactly when it lies in $J_{A_i}$, with probability at most $y_e/2$. For an inter-block edge $e$ of $G$, fix a boundary cut it crosses. By the coupling, $e \in J$ exactly when the unique crossing edge there is one of its copies in $\tilde{G}$. The probabilities of choosing these copies sum to $y_e/2$. Thus $\E[\chi^J \mid F] \le y/2$.

(iii) The edges of $\tilde{G}$ in $\delta(A^1)$ are exactly the edges of $\delta_{G_A}(A^1)$, and gluing preserves the distribution of $J_A$, so~\eqref{eq:hit-split} follows from~\eqref{eq:cut-crossing}.

(iv) Endpoint blocks are always visited, matching $Y_A/2 = 1$. By \Cref{lem:J1-structure}(c), an internal block $A = A_i$ is visited if and only if the edge in which $J$ crosses $\delta(S_{i-1})$ lies in $E(S_{i-1}, A_i)$. This happens with probability $y(S_{i-1}, A_i)/2 = Y_A/2$ by~\eqref{eq:YA-balance}.
\end{proof}

%======================================================================
\section{Reconnection Accounting and the \texorpdfstring{$3/2$}{3/2} Bound}\label{sec:charging}
%======================================================================

In this section we prove the reconnection bound~\eqref{eq:intro-reconn} and the $\frac{3}{2} c^\top x$ upper bound. Until \Cref{sec:upper-bound-proof}, fix any spanning tree $T$ such that $\cc(T[A]) \le 2$ for every block $A$, and let $F := T \cap I$. By the \emph{components of $F$} we mean the connected components of $(V, F)$; each lies inside one block, and the components inside a block $A$ are $A^0$ and, if $A$ is split, $A^1$.

\subsection{Charging \texorpdfstring{$\kappa(F)$}{kappa(F)} to Components}

We charge $\kappa(F)$ to the components of $F$ so that $A^0$ is charged exactly $p_A$ for every block $A \neq A_0$ (\Cref{lem:kruskal-charging}); a visit to $A$ then saves at least this amount. Fix a \emph{parent-first order} of the blocks with respect to $\Tblk$: $A_0$ comes first, and every other block comes after its parent. Extend it to a strict total order $\triangleleft$ on the components of $F$ by placing $A^0 \triangleleft A^1$ in each split block; thus $\{s\}$ is the $\triangleleft$-first component.

Run Kruskal's algorithm in the order $\prec$, starting from $(V, F)$. To distinguish them from the components of $F$, we call the connected components of the current graph \emph{clusters}; each cluster is a union of components of $F$, and its \emph{representative} is the $\triangleleft$-first component of $F$ it contains. When an edge $e$ merges two clusters with representatives $D \triangleleft D'$, we \emph{charge} $c_e$ to $D'$, which then stops being a representative. Every component $D \neq \{s\}$ is charged exactly once; let $\charge(D) \ge 0$ be its charge. By~\ref{K:integral}, the merging edges form a cheapest connecting forest for $(V, F)$, so $\kappa(F) = \sum_{D \neq \{s\}} \charge(D)$. For each block $A \ne A_0$, let $q_A := \charge(A^1)$ if $A$ is split and $q_A := 0$ otherwise.

To compare $F$ with $F \cup J$ we look at the algorithm at every cost threshold. For $h > 0$, let $\cW_h$ be the set of clusters once Kruskal's algorithm has processed all edges of cost less than $h$; by~\ref{K:integral}, these are the components of $(V, E_{<h} \cup F)$, and $N_h := |\cW_h| = \cc(V, E_{<h} \cup F)$. Let $W_s \in \cW_h$ be the cluster containing $s$, and for a component $D$ of $F$ let $W_h(D) \in \cW_h$ be the cluster containing $D$. A component $D \neq \{s\}$ is still a representative in $\cW_h$ if and only if $\charge(D) \ge h$, because it loses this status exactly when the edge charged to it is processed.

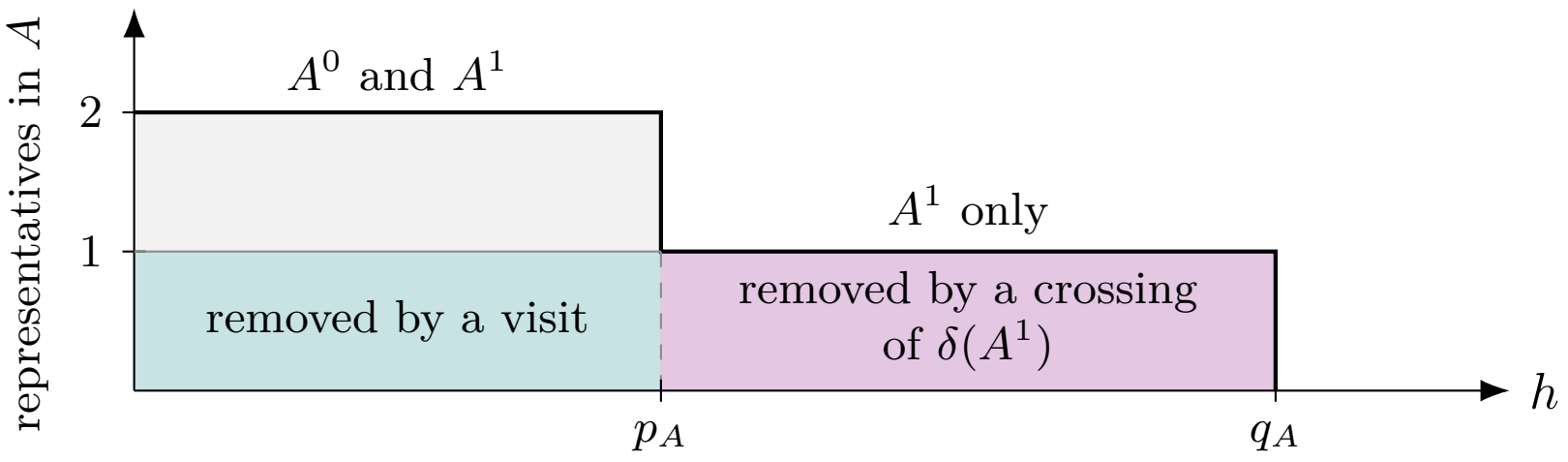
\begin{figure}[htbp]
\centering
\begin{tikzpicture}[x=1cm,y=0.95cm]
  \fill[teal!22] (0,0) rectangle (3.6,1);
  \fill[violet!22] (3.6,0) rectangle (7.8,1);
  \fill[gray!10] (0,1) rectangle (3.6,2);
  \draw[-{Latex[length=2mm]}] (0,0) -- (9.4,0) node[right, font=\small] {$h$};
  \draw[-{Latex[length=2mm]}] (0,0) -- (0,2.75);
  \node[rotate=90, font=\footnotesize, anchor=south] at (-0.45,1.2) {representatives in $A$};
  \foreach \y in {1,2} \draw (0.08,\y) -- (-0.08,\y) node[left, font=\footnotesize] {$\y$};
  \draw[thick] (0,2) -- (3.6,2) -- (3.6,1) -- (7.8,1) -- (7.8,0);
  \draw[black!45] (0,1) -- (3.6,1);
  \draw[dashed, black!45] (3.6,0) -- (3.6,1);
  \draw (3.6,0.08) -- (3.6,-0.08) node[below, font=\footnotesize] {$p_A$};
  \draw (7.8,0.08) -- (7.8,-0.08) node[below, font=\footnotesize] {$q_A$};
  \node[font=\footnotesize, align=center] at (1.8,0.5) {removed by a visit};
  \node[font=\footnotesize, align=center] at (5.7,0.5) {removed by a crossing\\of $\delta(A^1)$};
  \node[font=\footnotesize] at (1.8,2.3) {$A^0$ and $A^1$};
  \node[font=\footnotesize] at (5.7,1.3) {$A^1$ only};
\end{tikzpicture}
\caption{The number of representatives inside a split block $A$ as a function of the threshold $h$, drawn for $q_A > p_A$. By \Cref{lem:kruskal-charging}, $A^0$ is a representative for $h \le p_A$ and $A^1$ for $h \le q_A$, so the area under the step is $p_A + q_A$, the total charge of $A$. A visit to $A$ removes at least one representative at every $h \le p_A$, and a crossing of $\delta(A^1)$ removes $A^1$ at every $h$ with $p_A < h \le q_A$; together they remove area at least $p_A + (q_A - p_A)_+$ (\Cref{lem:reconn-saving}).}\label{fig:thresholds}
\end{figure}

In other words, the charge of a component $D \neq \{s\}$ is the length of the range $0 < h \le \charge(D)$ of thresholds at which $D$ is a representative, and $\kappa(F)$ is the total length of these ranges. Adding $J$ merges further clusters at each threshold $h$: if some representatives lose their status at $h$, the number of clusters at $h$ drops by the same number, and integrating over $h$ gives the saving $\kappa(F) - \kappa(F \cup J)$. So the saving is the total length that $J$ removes from these ranges. For a split block, \Cref{fig:thresholds} shows which parts of the ranges of $A^0$ and $A^1$ a visit and a crossing of $\delta(A^1)$ remove.

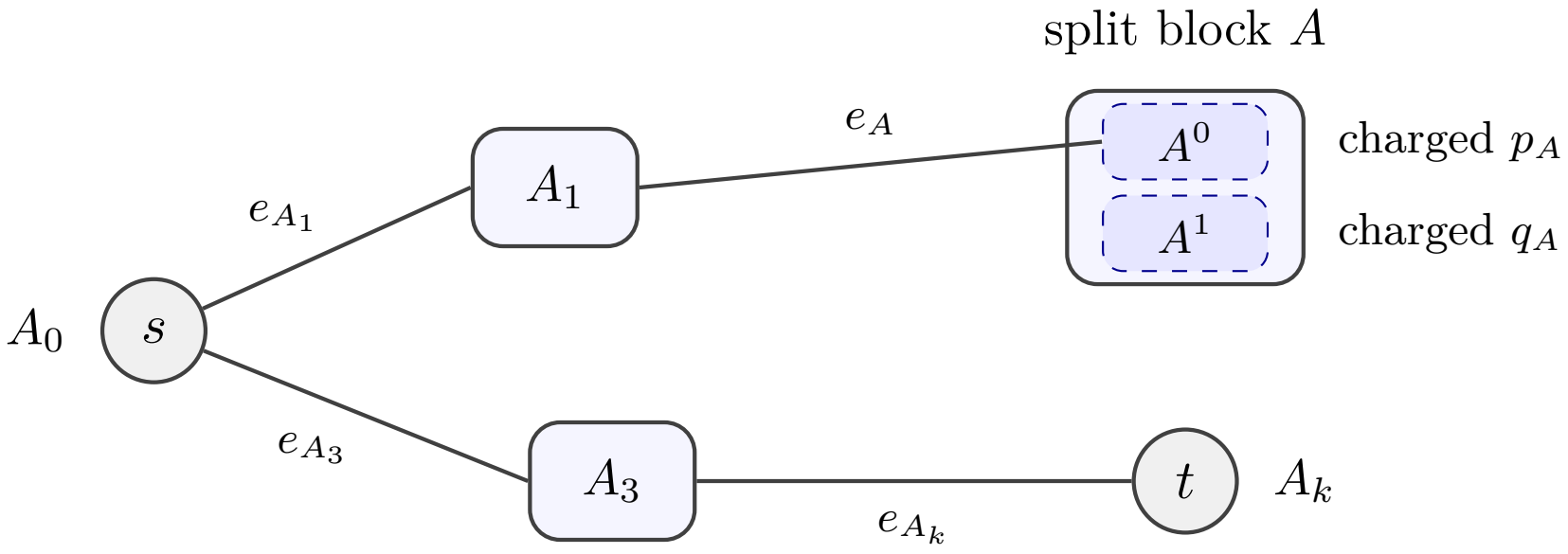
\begin{figure}[htbp]
\centering
\begin{tikzpicture}[
  blk/.style={draw=black!75, rounded corners=6pt, thick, fill=blue!4, minimum width=1.15cm, minimum height=0.82cm, font=\small},
  splitblk/.style={draw=black!75, rounded corners=6pt, thick, fill=blue!4, minimum width=1.65cm, minimum height=1.35cm},
  ep/.style={draw=black!75, circle, thick, fill=gray!12, minimum size=0.72cm, inner sep=1pt},
  comp/.style={draw=blue!55!black, dashed, rounded corners=4pt, fill=blue!10, minimum width=1.15cm, minimum height=0.45cm, font=\footnotesize},
  tedge/.style={draw=black!75, thick}
]
  \node[ep] (A0) at (0,0) {$s$};
  \node[left=3pt of A0, font=\small] {$A_0$};
  \node[blk] (A1) at (2.8, 1.0) {$A_1$};
  \node[splitblk] (A2) at (7.2, 1.0) {};
  \node[above=3pt of A2, font=\small] {split block $A$};
  \node[comp] (A20) at (7.2, 1.32) {$A^0$};
  \node[comp] (A21) at (7.2, 0.68) {$A^1$};
  \node[blk] (A3) at (3.2,-1.05) {$A_3$};
  \node[ep] (Ak) at (7.2,-1.05) {$t$};
  \node[right=3pt of Ak, font=\small] {$A_k$};

  \draw[tedge] (A0) -- node[above left=-1pt, font=\footnotesize] {$e_{A_1}$} (A1.west);
  \draw[tedge] (A1.east) -- node[above=2pt, font=\footnotesize] {$e_A$} (A20.west);
  \draw[tedge] (A0) -- node[below left=-1pt, font=\footnotesize] {$e_{A_3}$} (A3.west);
  \draw[tedge] (A3.east) -- node[below=2pt, font=\footnotesize] {$e_{A_k}$} (Ak.west);

  \node[right=10pt of A20, font=\footnotesize] {charged $p_A$};
  \node[right=10pt of A21, font=\footnotesize] {charged $q_A$};
\end{tikzpicture}
\caption{The block-level MST $\Tblk$ rooted at $A_0 = \{s\}$, with its edges labeled as parent edges; it contains $\supp(u)$. In a split block $A$, the component $A^0$ contains the endpoint of the parent edge $e_A$ and precedes $A^1$ in $\triangleleft$. Kruskal's algorithm started from $(V, F)$ charges $A^0$ exactly the parent-edge cost $p_A = c_{e_A}$ (\Cref{lem:kruskal-charging}) and charges $A^1$ some amount $q_A$.}\label{fig:block-mst}
\end{figure}

In the next lemma, $A^0$ is charged exactly the parent-edge cost $p_A$ (\Cref{fig:block-mst}) because no edge cheaper than $p_A$ leaves the subtree of $\Tblk$ rooted at $A$, which consists of the blocks whose path to $A_0$ in $\Tblk$ passes through $A$, including $A$ itself, and $A^0$ is the $\triangleleft$-first component of $F$ in that subtree.

\begin{lemma}[Kruskal component charging]\label{lem:kruskal-charging}
For every spanning tree $T$ such that $\cc(T[A]) \le 2$ for every block $A$, and $F := T \cap I$:
\begin{enumerate}[label=\textup{(\roman*)},itemsep=1pt]
\item For every block $A \neq A_0$, $\charge(A^0) = p_A$. In particular,
\begin{equation}\label{eq:kappa-F-decomp}
\kappa(F) = \sum_{i=1}^{k} \big(p_{A_i} + q_{A_i}\big).
\end{equation}
\item For every $h > 0$, the representatives of the clusters in $\cW_h \setminus \{W_s\}$ are exactly
\[
\{A^0 : A \neq A_0,\; h \le p_A\} \;\sqcup\; \{A^1 : A \text{ split},\; h \le q_A\}.
\]
\item If a split block $A$ satisfies $q_A < h \le p_A$, then $W_h(A^1) = W_h(A^0)$.
\end{enumerate}
\end{lemma}

\begin{proof}
Fix a block $A \neq A_0$. Let $D_\pi$ be the component of $F$ in $\pi(A)$ that contains the other endpoint of $e_A$. Since $\pi(A)$ precedes $A$ in the parent-first order, $D_\pi \triangleleft A^0$. The edge $e_A$ joins $A^0$ and $D_\pi$ and costs $p_A$, so once Kruskal's algorithm has processed $e_A$, the cluster of $A^0$ contains $D_\pi$ and $A^0$ is no longer a representative. Hence $\charge(A^0) \le p_A$.

For the reverse inequality, let $V_A$ be the union of the blocks in the subtree of $\Tblk$ rooted at $A$. By the cut property~\ref{K:cut} applied to $e_A$, every edge of $G$ between $V_A$ and $V \setminus V_A$ has cost at least $p_A$. Hence for $h \le p_A$, no edge of $E_{<h} \cup F$ leaves $V_A$, and every cluster in $\cW_h$ that meets $A$ lies inside $V_A$. Since the block order is parent-first, all other blocks of the subtree come after $A$, so $A^0$ is the $\triangleleft$-first component of $F$ inside $V_A$, and, if $A$ is split, $A^1$ is the second. Consequently, for every $h \le p_A$:
\begin{itemize}[itemsep=1pt]
\item $W_h(A^0) \subseteq V_A$ has representative $A^0$, so $\charge(A^0) \ge h$. Taking $h = p_A$ when $p_A > 0$ gives $\charge(A^0) \ge p_A$; for $p_A = 0$ this is automatic. Together with the first paragraph, this proves~(i), and~(ii) follows because a component $D \neq \{s\}$ is a representative in $\cW_h$ exactly when $\charge(D) \ge h$.
\item If $A$ is split and $q_A < h$, then by~(ii) $A^1$ is not the representative of $W_h(A^1) \subseteq V_A$, so the representative precedes $A^1$ inside $V_A$. The only such component is $A^0$, so $W_h(A^1) = W_h(A^0)$, proving~(iii). \qedhere
\end{itemize}
\end{proof}

\subsection{What the Parity Correction Saves}

For every $J \in \cJ_1$ and every block $A \neq A_0$, define the indicators
\[
\vis_A(J) := \1\big[J \text{ visits } A\big], \qquad
\cross_A(J) := \begin{cases}
\1\big[J \cap \delta(A^1) \neq \emptyset\big] & \text{if } A \text{ is split}, \\
0 & \text{if } A \text{ is unsplit},
\end{cases}
\]
and write $(z)_+ := \max(z, 0)$.

The indicator $\cross_A$ tests only $\delta(A^1)$, and the order $A^0 \triangleleft A^1$ explains why. If $A^0$ and $A^1$ still represent different clusters, an edge of $J$ joining them crosses both cuts, but adding it removes only $A^1$ from the list of representatives.

\begin{lemma}[Reconnection saving]\label{lem:reconn-saving}
For every spanning tree $T$ such that $\cc(T[A]) \le 2$ for every block $A$, $F := T \cap I$, and every $J \in \cJ_1$,
\begin{equation}\label{eq:reconn-saving}
\kappa(F \cup J) \le \kappa(F) - \sum_{i=1}^{k} \Big[ p_{A_i} \vis_{A_i}(J) + (q_{A_i} - p_{A_i})_+ \cross_{A_i}(J) \Big].
\end{equation}
\end{lemma}

\begin{proof}
Fix $h > 0$. Adding $J$ to $E_{<h} \cup F$ merges some clusters of $\cW_h$; let $N'_h := \cc(V, E_{<h} \cup F \cup J)$. Give each new cluster the $\triangleleft$-first of the representatives it contains. Then exactly $N_h - N'_h$ old representatives lose their status, and by~\eqref{eq:kruskal-integral},
\[
\kappa(F) - \kappa(F \cup J) = \int_0^\infty (N_h - N'_h)\, dh.
\]
By \Cref{lem:J1-structure}(a), after adding $J$, every endpoint of an inter-block edge of $J$ lies in the cluster of $s$, whose representative $\{s\}$ is the $\triangleleft$-first component of $F$. For each block $A \neq A_0$, we exhibit a representative from $A$ that loses its status in each of the following two situations.

\paragraph{A visit, at thresholds $h \le p_A$.} Suppose $J$ visits $A$, and let $v \in A$ be an endpoint of an inter-block edge of $J$. Before adding $J$, the cluster containing $v$ has a representative in $A$. Indeed, if $v \in A^0$, this representative is $A^0$ by \Cref{lem:kruskal-charging}(ii). If $v \in A^1$ and $h \le q_A$, it is $A^1$, again by \Cref{lem:kruskal-charging}(ii). If $v \in A^1$ and $q_A < h \le p_A$, then $A^0$ and $A^1$ lie in the same cluster by \Cref{lem:kruskal-charging}(iii), and the representative is $A^0$. This cluster is not $W_s$, and after adding $J$ it merges with the cluster of $s$, so its representative loses its status.

\paragraph{A crossing of $\delta(A^1)$, at thresholds $p_A < h \le q_A$.} Suppose $A$ is split and $J$ crosses $\delta(A^1)$. Since $h \le q_A$, the component $A^1$ is a representative before adding $J$. Let $g \in J \cap \delta(A^1)$. If $g$ is an inter-block edge, its endpoint in $A^1$ joins the cluster of $s$. Otherwise $g$ joins $A^1$ to $A^0 \triangleleft A^1$. In both cases the new cluster of $A^1$ contains a component of $F$ that precedes $A^1$, so $A^1$ loses its status.

Representatives exhibited for different blocks are different components of $F$, since they lie in different blocks, and for a fixed block the two situations concern disjoint ranges of $h$. Consequently,
\[
N_h - N'_h \ge
\sum_{i=1}^{k} \Big(
   \vis_{A_i}(J)\,\1[h \le p_{A_i}]
   + \cross_{A_i}(J)\,\1[p_{A_i} < h \le q_{A_i}]
\Big).
\]
Integrating over $h > 0$, a visit contributes over an interval of length $p_A$ and a crossing of $\delta(A^1)$ over an interval of length $(q_A - p_A)_+$, which is empty when $q_A \le p_A$. This proves~\eqref{eq:reconn-saving}.
\end{proof}

\subsection{Proof of the \texorpdfstring{$3/2$}{3/2} Upper Bound}\label{sec:upper-bound-proof}

Taking expectations over $J$ turns visits into probability $Y_A/2$ and crossings of $\delta(A^1)$ into probability at least $1/2$. Since $B$ is doubled, the crossing probability $1/2$ exactly offsets the excess $(q_A - p_A)_+$ of $A^1$.

\begin{lemma}\label{lem:cond-reconn}
For every spanning tree $T$ such that $\cc(T[A]) \le 2$ for every block $A$, with $F := T \cap I$, under the conditional distribution of $J$ given $F$ from \Cref{prop:glued-J},
\begin{equation}\label{eq:cond-reconn}
2\,\E\big[\kappa(F \cup J) \mid F\big] \le \kappa(F) - \sum_{i=1}^{k} p_{A_i}\big(Y_{A_i} - \cc(F[A_i])\big).
\end{equation}
\end{lemma}

\begin{proof}
By \Cref{prop:glued-J}(i), every outcome of $J$ lies in $\cJ_1$. By \Cref{lem:reconn-saving} and~\eqref{eq:kappa-F-decomp},
\[
2\,\E[\kappa(F \cup J) \mid F] - \kappa(F)
\le \sum_{i=1}^{k} \Big( p_{A_i} + q_{A_i} - 2 p_{A_i}\,\E[\vis_{A_i}(J) \mid F] - 2 (q_{A_i} - p_{A_i})_+\,\E[\cross_{A_i}(J) \mid F] \Big).
\]
For every block $A \neq A_0$, we have $2\,\E[\vis_A(J) \mid F] = Y_A$ by~\eqref{eq:visit-prob}, and if $A$ is split, then $2\,\E[\cross_A(J) \mid F] \ge 1$ by~\eqref{eq:hit-split}. We bound the term of $A$ in three cases.
\begin{itemize}[itemsep=1pt]
\item If $A$ is unsplit ($\cc(F[A]) = 1$ and $q_A = 0$), the term equals $p_A - p_A Y_A = -p_A(Y_A - \cc(F[A]))$.
\item If $A$ is split ($\cc(F[A]) = 2$) and $q_A \ge p_A$, the term is at most $p_A + q_A - p_A Y_A - (q_A - p_A) = p_A(2 - Y_A) = -p_A(Y_A - \cc(F[A]))$.
\item If $A$ is split ($\cc(F[A]) = 2$) and $q_A < p_A$, then $(q_A - p_A)_+ = 0$, and the term equals $p_A + q_A - p_A Y_A < 2p_A - p_A Y_A = -p_A(Y_A - \cc(F[A]))$.
\end{itemize}
Summing over $i = 1, \dots, k$ yields~\eqref{eq:cond-reconn}.
\end{proof}

\begin{theorem}\label{thm:upper-bound}
For every feasible solution $x$ to~\eqref{eq:hk-lp}, there is a path from $s$ to $t$ in $G$ that visits every vertex exactly once and costs at most $\frac{3}{2} c^\top x$.
\end{theorem}

\begin{proof}
Let $T$ be drawn from the distribution of \Cref{lem:two-comp-trees}. Every outcome satisfies $\cc(T[A]) \le 2$ for every block $A$, so the results above apply to it. Take expectations of~\eqref{eq:cond-reconn} over $T$, and use~\eqref{eq:expected-cc} and \Cref{lem:block-mst}:
\[
2\,\E[\kappa(F \cup J)]
\le \E[\kappa(F)] - \sum_{i=1}^{k} p_{A_i}\big(Y_{A_i} - 1 - r_{A_i}\big)
= \E[\kappa(F)] - \sum_{i=1}^{k} p_{A_i} \gamma_{A_i}
\le \E[\kappa(F)] - \frac{1}{2} c^\top u.
\]
Since $F \cup (T \cap O) = T$ is connected, $\kappa(F) \le c(T \cap O)$, and therefore
\begin{equation}\label{eq:tree-saving}
\E\big[c(T \cap O) - 2\kappa(F \cup J)\big] \ge \frac{1}{2} c^\top u.
\end{equation}
In words, replacing the dropped tree edges by two copies of a cheapest connecting forest for $F \uplusdot J$ saves at least $\frac{1}{2} c^\top u$ in expectation, which is exactly the extra cost of raising $x$. Since $\E[c(T \cap O)] = c^\top x|_O$, inequality~\eqref{eq:tree-saving} is~\eqref{eq:budget-B}. Moreover, \eqref{eq:budget-F} holds by \Cref{lem:two-comp-trees} and~\eqref{eq:budget-J} by \Cref{prop:glued-J}(ii). Adding~\eqref{eq:budget-F}--\eqref{eq:budget-B} gives $\E[c(F) + c(J) + 2\kappa(F \cup J)] \le \frac{3}{2} c^\top x$. So there are outcomes $F$ and $J$ and a cheapest connecting forest $B$ for $(V, F \uplusdot J)$ with $c(F) + c(J) + 2c(B) \le \frac{3}{2} c^\top x$. The connected multigraph $(V, F \uplusdot J \uplusdot B \uplusdot B)$ has odd-degree vertices $s$ and $t$, so it has an Eulerian trail from $s$ to $t$. Shortcutting repeated vertices (keeping $s$ only at the start, $t$ only at the end, and every other vertex at its first appearance) produces a path from $s$ to $t$ that visits every vertex exactly once and costs at most $\frac{3}{2} c^\top x$ by the triangle inequality.
\end{proof}

%======================================================================
\section{A Deterministic Polynomial-Time Algorithm}\label{sec:algorithm}
%======================================================================

We now turn the analysis into a deterministic polynomial-time algorithm that rounds any feasible solution $x$ to~\eqref{eq:hk-lp} into a path from $s$ to $t$ that visits every vertex exactly once and costs at most $\frac{3}{2} c^\top x$. The algorithm never computes the distributions of \Cref{lem:two-comp-trees,lem:cut-crossing} or any cycle decomposition.

\subsection{The Two-Stage Algorithm and Its Cost Bound}

By \Cref{lem:reconn-saving}, our upper bound on $c(F) + c(J) + 2\kappa(F \cup J)$ depends on $J$ only through $c(J)$ and the indicators $\vis_{A_i}(J)$ and $\cross_{A_i}(J)$. After averaging over $J$ as in \Cref{lem:cond-reconn} and bounding $c(F) + \kappa(F)$ by $c(T)$, as the dropped tree edges reconnect $F$, it depends on $T$ only through an affine function of $\chi^T$, because $\cc(T[A]) = |A| - |T \cap E(A)|$. Accordingly, define
\begin{align}
\Psi(T) &:= c(T) + \sum_{i=1}^{k} p_{A_i}\big(\cc(T[A_i]) - Y_{A_i}\big), \label{eq:DT-obj} \\
\Phi(J) &:= c(J) - 2 \sum_{i=1}^{k} \Big[ p_{A_i} \vis_{A_i}(J) + (q_{A_i} - p_{A_i})_+ \cross_{A_i}(J) \Big], \label{eq:J-obj}
\end{align}
where the values $q_{A_i}$ are computed as in \Cref{lem:kruskal-charging} once $F = T \cap I$ is fixed.

\medskip
\noindent\begin{minipage}{\linewidth}
\hrule height 0.8pt
\vspace{4pt}
\noindent\textbf{Algorithm 1:} Rounding an LP solution for Path TSP
\vspace{3pt}
\hrule height 0.4pt
\vspace{4pt}
\begin{enumerate}[label=\textbf{\arabic*.},leftmargin=*,itemsep=2pt,topsep=2pt]
\item Given a feasible solution $x$ to~\eqref{eq:hk-lp}, return the path $st$ if $n = 2$. Otherwise, enumerate the narrow cuts of $x$, compute $u$ via~\eqref{eq:u-def}, form the blocks $A_0, \dots, A_k$, and compute the block-level MST $\Tblk$ with its parent edges $e_{A_i}$ and costs $p_{A_i}$.
\item \emph{(Stage 1)} Among all spanning trees $T$ of $G$ with $\cc(T[A]) \le 2$ for every block $A$, compute a minimizer of $\Psi(T)$ by weighted matroid intersection.
\item Set $F := T \cap I$ and $Q := \odd(F) \symdiff \{s, t\}$, name the components $A^0, A^1$ of each split block using $e_A$, and run Kruskal's algorithm from $(V, F)$ as in \Cref{lem:kruskal-charging} to obtain the values $q_{A_i}$.
\item \emph{(Stage 2)} Compute a minimizer $J \in \cJ_1$ of $\Phi(J)$ by the layered shortest-path computation of \Cref{sec:stage2-dp}.
\item Compute a cheapest connecting forest $B$ for $(V, F \uplusdot J)$, double it, take an Eulerian trail from $s$ to $t$ in $(V, F \uplusdot J \uplusdot B \uplusdot B)$, and return the path from $s$ to $t$ obtained from it by shortcutting as in the proof of \Cref{thm:upper-bound}.
\end{enumerate}
\vspace{2pt}
\hrule height 0.8pt
\end{minipage}
\medskip

\begin{proposition}\label{prop:det-guarantee}
Algorithm~1 outputs a path from $s$ to $t$ that visits every vertex exactly once and costs at most $\frac{3}{2} c^\top x$.
\end{proposition}

\begin{proof}
The minimizer $T$ from Stage~1 is at least as good as the average over the distribution of \Cref{lem:two-comp-trees}. By~\eqref{eq:expected-cc} and \Cref{lem:block-mst},
\begin{equation}\label{eq:DT-bound}
\Psi(T) \le c^\top x + \sum_{i=1}^{k} p_{A_i}\big(1 + r_{A_i} - Y_{A_i}\big) = c^\top x - \sum_{i=1}^{k} p_{A_i} \gamma_{A_i} \le c^\top x - \frac{1}{2} c^\top u.
\end{equation}
Since $\cc(T[A]) \le 2$ for every block $A$, the results of \Cref{sec:gluing,sec:charging} apply to $T$. For the resulting $F = T \cap I$ and the join $J \in \cJ_1$ from Stage~2, \Cref{lem:reconn-saving} gives $c(F) + c(J) + 2c(B) \le c(F) + 2\kappa(F) + \Phi(J)$. By \Cref{prop:glued-J}(i), every outcome of the random join of \Cref{sec:gluing} is a member of $\cJ_1$ with the same cost and the same indicators. So $\Phi(J) = \min_{J' \in \cJ_1} \Phi(J')$ is at most its expectation under \Cref{prop:glued-J}, and the computation in the proof of \Cref{lem:cond-reconn} gives
\[
2\kappa(F) + \min_{J' \in \cJ_1} \Phi(J')
\le \frac{1}{2} c^\top y + \kappa(F) + \sum_{i=1}^{k} p_{A_i}\big(\cc(T[A_i]) - Y_{A_i}\big).
\]
Adding $c(F)$ and using $c(F) + \kappa(F) \le c(F) + c(T \cap O) = c(T)$ yields
\[
c(F) + c(J) + 2c(B) \le \frac{1}{2} c^\top y + \Psi(T) \le \frac{1}{2}\big(c^\top x + c^\top u\big) + \Big(c^\top x - \frac{1}{2} c^\top u\Big) = \frac{3}{2} c^\top x
\]
by~\eqref{eq:DT-bound}.
\end{proof}

\subsection{Stage 2 as a Layered Shortest-Path Problem}\label{sec:stage2-dp}

By \Cref{lem:J1-structure}, a join $J \in \cJ_1$ is described by its crossing edges $g_i \in \delta(S_i)$ ($0 \le i \le k-1$) together with its intra-block parts $J_i := J \cap E(A_i)$ ($1 \le i \le k-1$). Across each internal block $A_i$, the pair $(g_{i-1}, g_i)$ is of one of two types:
\begin{enumerate}[label=\textup{(\arabic*)},itemsep=1pt]
\item \emph{Skip:} $g_{i-1} = g_i$, an edge from $S_{i-1}$ to $V \setminus S_i$ that skips $A_i$;
\item \emph{Visit:} $g_{i-1}$ enters $A_i$ at some vertex $v_{\mathrm{in}}$ and $g_i$ leaves $A_i$ from some vertex $v_{\mathrm{out}}$.
\end{enumerate}
The degree of a vertex $v \in A_i$ in $J$ is its degree in $J_i$, plus one for each of $v_{\mathrm{in}}, v_{\mathrm{out}}$ that equals $v$ in a Visit. So $J$ has the right parity inside $A_i$ exactly when $\odd(J_i) = Q'_i$, where
\[
Q'_i := \begin{cases}
Q \cap A_i & \text{for a Skip}, \\
(Q \cap A_i) \symdiff \{v_{\mathrm{in}}\} \symdiff \{v_{\mathrm{out}}\} & \text{for a Visit};
\end{cases}
\]
in both cases $|Q'_i|$ is even. Conversely, any sequence $g_0 \in \delta(s), \dots, g_{k-1} \in \delta(t)$ of Skip and Visit pairs, together with sets $J_i \subseteq E(A_i)$ with $\odd(J_i) = Q'_i$, defines a member of $\cJ_1$: an edge from $A_j$ to $A_\ell$ ($j < \ell$) is carried unchanged across $A_{j+1}, \dots, A_{\ell-1}$ by Skips, so the distinct edges among the $g_i$ cross every boundary cut exactly once.

The objective decomposes along this description. The inter-block edges of $J$ are $g_0$ and the edges $g_i$ that leave $A_i$ in a Visit; the block $A_k$ is always visited; and for a split block $A_i$, an edge of $J$ in $\delta(A_i^1)$ either lies in $J_i$ or is an inter-block edge with an endpoint in $A_i$, which crosses $\delta(S_{i-1})$ or $\delta(S_i)$ and is therefore $g_{i-1}$ or $g_i$. Hence
\begin{equation}\label{eq:Phi-decomp}
\Phi(J) = c(J \cap O) - \sum_{i=1}^{k} 2p_{A_i} \vis_{A_i}(J) + \sum_{i=1}^{k-1} \phi_i(g_{i-1}, g_i; J_i),
\end{equation}
where $\phi_i(g_{i-1}, g_i; J_i) := c(J_i)$ if $A_i$ is unsplit, and
\[
\phi_i(g_{i-1}, g_i; J_i) := c(J_i) - 2(q_{A_i} - p_{A_i})_+\,\1\big[(\{g_{i-1}, g_i\} \cup J_i) \cap \delta(A_i^1) \neq \emptyset\big]
\]
if $A_i$ is split.

We minimize~\eqref{eq:Phi-decomp} by a shortest-path computation in a layered directed graph. Layer $i$ ($0 \le i \le k - 1$) has one node for each edge of $\delta(S_i)$. Each node $g_0 \in \delta(s)$ of layer $0$ starts with distance $c_{g_0} - 2p_{A_k}$, the term $-2p_{A_k}$ accounting for the always-visited block $A_k$. For $1 \le i \le k - 1$, the arcs from layer $i-1$ to layer $i$ correspond to Skip and Visit pairs across $A_i$:
\begin{itemize}[itemsep=1pt]
\item a Skip arc $g \to g$ for each $g \in \delta(S_{i-1}) \cap \delta(S_i)$, of length $\min_{J_i} \phi_i(g, g; J_i)$;
\item a Visit arc $g \to g'$ for each $g \in E(S_{i-1}, A_i)$ and $g' \in E(A_i, V \setminus S_i)$, of length $c_{g'} - 2p_{A_i} + \min_{J_i} \phi_i(g, g'; J_i)$, so that every inter-block edge of $J$ is paid for once, at the block where it starts;
\end{itemize}
where the minima are over $J_i \subseteq E(A_i)$ with $\odd(J_i) = Q'_i$.

It remains to evaluate these minima. Let $M$ be the minimum cost of a $Q'_i$-join in $(A_i, E(A_i))$. If $A_i$ is unsplit, then $\phi_i = c(J_i)$, and the minimum is $M$. If $A_i$ is split and either $(q_{A_i} - p_{A_i})_+ = 0$ or $\{g_{i-1}, g_i\}$ already crosses $\delta(A_i^1)$, the second term of $\phi_i$ does not depend on $J_i$, and the minimum is $M$ plus this term. Otherwise, let $\rho := 2(q_{A_i} - p_{A_i})_+ > 0$, and let $M_\times$ be the minimum cost of a $Q'_i$-join in $(A_i, E(A_i))$ that crosses $\delta(A_i^1)$, or $+\infty$ if there is none. A join $J_i$ that does not cross $\delta(A_i^1)$ has $\phi_i = c(J_i) \ge M$, and one that crosses it has $\phi_i = c(J_i) - \rho \ge M_\times - \rho$. Conversely, a cheapest $Q'_i$-join has $\phi_i \le M$, and when $M_\times < \infty$, a cheapest $Q'_i$-join crossing $\delta(A_i^1)$ has $\phi_i = M_\times - \rho$. So the minimum is $\min\{M, M_\times - \rho\}$. To compute $M_\times$, we try each edge $f \in E(A_i) \cap \delta(A_i^1)$: removing $f$ from a $Q'_i$-join that contains $f$ leaves a $(Q'_i \symdiff \odd(\{f\}))$-join in $(A_i, E(A_i) \setminus \{f\})$, and adding $f$ to such a join gives a $Q'_i$-join that crosses $\delta(A_i^1)$. Hence $M_\times$ is the minimum over $f$ of $c_f$ plus the minimum cost of a $(Q'_i \symdiff \odd(\{f\}))$-join in $(A_i, E(A_i) \setminus \{f\})$, skipping the choices of $f$ for which no such join exists. Every arc goes from one layer to the next, so the layered graph is acyclic, and shortest distances can be computed layer by layer even though some arc lengths are negative. A path from a node $g_0$ of layer $0$ to a node of layer $k - 1$ (whose nodes are the edges of $\delta(s)$ and $\delta(t)$, respectively) minimizing the initial distance $c_{g_0} - 2p_{A_k}$ plus the sum of its arc lengths therefore yields a minimizer of~\eqref{eq:J-obj} over $\cJ_1$.

\begin{theorem}\label{thm:alg}
Given a Path TSP instance $(G, c, s, t)$ and a feasible solution $x$ to~\eqref{eq:hk-lp}, Algorithm~1 runs in polynomial time and returns a path from $s$ to $t$ that visits every vertex exactly once and costs at most $\frac{3}{2} c^\top x$.
\end{theorem}

\begin{proof}
Correctness follows from \Cref{prop:det-guarantee} and the exactness of the shortest-path computation above. For the running time, note first that if $x$ is not given, an optimal solution to~\eqref{eq:hk-lp} can be computed in polynomial time, for example by the ellipsoid method~\cite{GrotschelLovaszSchrijver1981}, since adding an edge between $s$ and $t$ with value $1$ reduces separation of the cut constraints to a global minimum cut computation.

As observed by Traub and Vygen~\cite{TraubVygen2019JACM}, all narrow cuts of $x$ can be found by polynomially many minimum-cut computations. Because the narrow cuts form a chain (\Cref{lem:narrow-chain}), for each narrow cut there is a pair $\{v, w\}$ of vertices separated by this cut and by no other narrow cut, so a minimum $v$-$w$ cut with respect to $x$ for every pair $\{v, w\}$ recovers all narrow cuts. Computing $u$ via~\eqref{eq:u-def}, the blocks, and $\Tblk$ then takes polynomial time.

In Stage~1, $\Psi(T)$ is an affine function of $\chi^T$. Replacing $T$ by its complement $E \setminus T$ turns the minimization into a minimum-weight maximum-cardinality matroid intersection problem for the cographic matroid $M_1$ and the partition matroid $M_2$ from the proof of \Cref{lem:two-comp-trees}, which is solvable in polynomial time~\cite[Section~41.3]{Schrijver2003}. Running Kruskal's algorithm from $(V, F)$ computes the values $q_{A_i}$. In Stage~2, the layered graph has $k \le n - 1$ layers with at most $|E|$ nodes each; each arc length requires at most $|E(A_i)| + 1$ minimum-cost join computations with nonnegative costs, each of which reduces to shortest-path computations and a minimum-weight perfect matching problem~\cite{EdmondsJohnson1973}, which is solvable in polynomial time~\cite{Edmonds1965}. Finally, computing $B$ and shortcutting an Eulerian trail from $s$ to $t$ take polynomial time.
\end{proof}

Combining \Cref{thm:alg} with the well-known $3/2$ lower bound on the integrality gap of~\eqref{eq:hk-lp} (see, e.g.,~\cite{AnKleinbergShmoys2015}) completes the proof of \Cref{thm:main}.

%======================================================================
\section{Proof of the Cut-Crossing Lemma}\label{sec:cut-crossing-proof}
%======================================================================

In this section and the next, $G = (V, E)$ is a loopless multigraph whose parallel edges are distinguished, a \emph{cycle} is a simple cycle, identified with its edge set (two parallel edges form a cycle of length $2$), and all cuts are cuts in the sense of \Cref{sec:prelim}. We first state Seymour's description of nonnegative combinations of cycles, then our strengthening, and then derive the Cut-Crossing Lemma from it. The strengthening itself is proved in \Cref{sec:cycle-decomp}.

\subsection{Cycle Decompositions}

For a vector $w \in \R_{\ge 0}^E$, we call $w_e$ the \emph{weight} of an edge $e$ and $w(\delta(U))$ the weight of the cut $\delta(U)$. The vector $w$ is a nonnegative combination of cycles only if
\begin{equation}\label{eq:cut-cond}
2 w_e \le w(\delta(U)) \qquad \forall\, \emptyset \neq U \subsetneq V,\ e \in \delta(U),
\end{equation}
because every cycle through an edge $e \in \delta(U)$ contains a second edge of $\delta(U)$. Seymour showed that this condition is also sufficient.

\begin{lemma}[Seymour~\cite{Seymour1979}]\label{lem:ordinary-cycle}
If $w \in \R_{\ge 0}^E$ satisfies~\eqref{eq:cut-cond}, then $w = \sum_C \mu_C \chi^C$ for some cycles $C$ and coefficients $\mu_C \ge 0$.
\end{lemma}

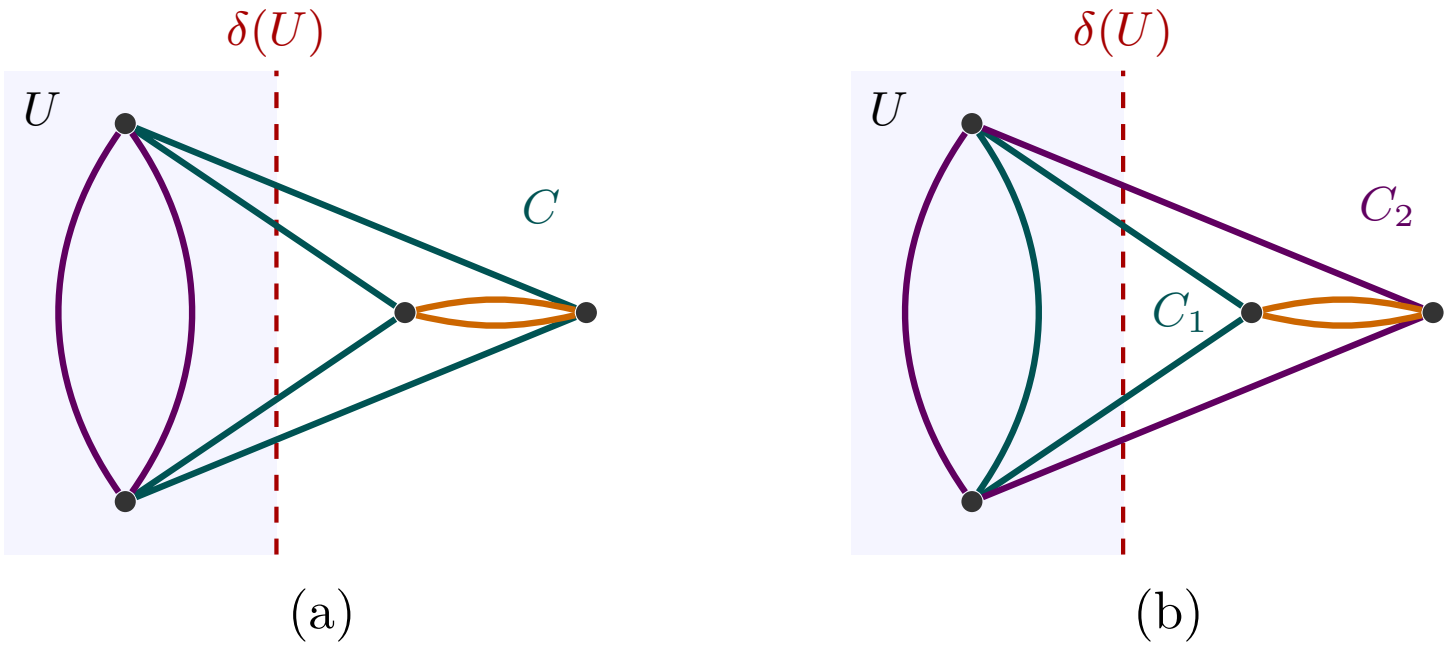
\begin{figure}[htbp]
\centering
\begin{tikzpicture}[
  v/.style={circle, fill=black!80, inner sep=1.4pt},
  cyA/.style={draw=teal!65!black, very thick},
  cyB/.style={draw=violet!75!black, very thick},
  cyC/.style={draw=orange!80!black, very thick}
]
  \foreach \dx/\lab in {0/{(a)}, 5.6/{(b)}} {
    \begin{scope}[xshift=\dx cm]
      \fill[blue!4] (-1.8,-1.1) rectangle (0,2.1);
      \draw[red!65!black, dashed, thick] (0,-1.1) -- (0,2.1);
      \node[red!65!black, font=\footnotesize] at (0,2.35) {$\delta(U)$};
      \node[font=\footnotesize] at (-1.55,1.85) {$U$};
      \node[font=\small] at (0.3,-1.5) {\lab};
    \end{scope}
  }
  % (a): one cycle crossing four times, plus a 2-cycle
  \begin{scope}
    \node[v] (u1) at (-1.0,1.75) {};
    \node[v] (u2) at (-1.0,-0.75) {};
    \node[v] (v1) at (0.85,0.5) {};
    \node[v] (v2) at (2.05,0.5) {};
    \draw[cyA] (u1) -- (v1) -- (u2) -- (v2) -- (u1);
    \draw[cyB] (u1) to[bend right=35] (u2);
    \draw[cyB] (u1) to[bend left=35] (u2);
    \draw[cyC] (v1) to[bend left=13] (v2);
    \draw[cyC] (v1) to[bend right=13] (v2);
    \node[font=\footnotesize, teal!65!black] at (1.75,1.2) {$C$};
  \end{scope}
  % (b): two triangles, each crossing twice
  \begin{scope}[xshift=5.6cm]
    \node[v] (u1) at (-1.0,1.75) {};
    \node[v] (u2) at (-1.0,-0.75) {};
    \node[v] (v1) at (0.85,0.5) {};
    \node[v] (v2) at (2.05,0.5) {};
    \draw[cyA] (u1) -- (v1) -- (u2);
    \draw[cyA] (u1) to[bend left=35] (u2);
    \draw[cyB] (u1) -- (v2) -- (u2);
    \draw[cyB] (u1) to[bend right=35] (u2);
    \draw[cyC] (v1) to[bend left=13] (v2);
    \draw[cyC] (v1) to[bend right=13] (v2);
    \node[font=\footnotesize, teal!65!black] at (0.38,0.5) {$C_1$};
    \node[font=\footnotesize, violet!75!black] at (1.75,1.2) {$C_2$};
  \end{scope}
\end{tikzpicture}
\caption{Two decompositions of the same vector $w$, which equals $\frac{1}{2}$ on each of the eight edges; each of the two pairs of parallel edges forms a cycle of length $2$. Every cut has weight at least $2$, and $w(\delta(U)) = 2$. (a)~The cycle $C$, which crosses $\delta(U)$ four times, and the two cycles of length $2$ each receive coefficient $\frac{1}{2}$. Then $C$ contributes $4 \cdot \frac{1}{2} = 2$ to $w(\delta(U))$, but the cycles crossing $\delta(U)$ have total coefficient only $\frac{1}{2}$. (b)~The triangles $C_1$ and $C_2$, each using one of the parallel edges inside $U$, and the cycle of length $2$ outside $U$ each receive coefficient $\frac{1}{2}$; the triangles cross $\delta(U)$ twice each, so the cycles crossing $\delta(U)$ have total coefficient $1$. This matters for flips: for $Q = \emptyset$, $y = w$, and the cost $d$ equal to $1$ on $\delta(U)$ and $0$ elsewhere, the cheapest join is $J_0 = \emptyset$ and the budget is $d^\top y = 2$; flipping $C$, that is, replacing $J_0$ by $J_0 \symdiff C$, costs $4$, while flipping $C_1$ or $C_2$ costs $2$. The Cycle Decomposition Lemma provides decompositions like~(b), counting each cycle that crosses $\delta(U)$ once.}\label{fig:multi-cross}
\end{figure}

For the Cut-Crossing Lemma we need more: if a cut has large weight, then the cycles crossing it should have large total coefficient. \Cref{lem:ordinary-cycle} does not provide this, because a cycle that crosses a cut many times contributes to the weight of the cut many times (\Cref{fig:multi-cross}). Our strengthening guarantees total coefficient at least $1$ on every cut that separates two designated vertices, with each cycle that crosses the cut counted once. For distinct vertices $a$ and $b$, we call a cut $\delta(U)$ with $a \in U$ and $b \notin U$ an \emph{$a$-$b$ cut}.

\begin{lemma}[Cycle Decomposition Lemma]\label{lem:cycle-decomp}
Fix two distinct vertices $a, b$ of a loopless multigraph $G = (V, E)$, and let $w \in \R_{\ge 0}^E$ satisfy~\eqref{eq:cut-cond} and
\begin{equation}\label{eq:ab-cond}
w(\delta(U)) \ge 2 \qquad \forall\, U \colon a \in U \subseteq V \setminus \{b\}.
\end{equation}
Then there are cycles $C$ and coefficients $\mu_C \ge 0$ such that
\begin{equation}\label{eq:cycle-decomp-conc}
w = \sum_{C} \mu_C \chi^C \qquad \text{and} \qquad \sum_{C \,:\, C \cap \delta(U) \neq \emptyset} \mu_C \ge 1 \quad \forall\, U \colon a \in U \subseteq V \setminus \{b\}.
\end{equation}
\end{lemma}

In other words, \eqref{eq:ab-cond} asks every $a$-$b$ cut to have weight at least $2$, and the conclusion asks the cycles crossing it to have total coefficient at least $1$. In the second sum of~\eqref{eq:cycle-decomp-conc}, each cycle is counted once, regardless of how many edges of the cut it uses.

\subsection{Deriving the Cut-Crossing Lemma}

The Cut-Crossing Lemma asks for a random $Q$-join $J$ with $\E[\chi^J] \le y/2$ that crosses a given cut $\delta(U)$ with probability at least $1/2$. The crossing probability $1/2$ suggests working with two $Q$-joins at a time.

\begin{proof}[Proof of \Cref{lem:cut-crossing}]
Since $y(\delta(S)) \ge 2$ for every cut $\delta(S)$, the graph $(V, \supp(y))$ is connected, so the set $\cJ$ of $Q$-joins of $G$ is nonempty. Call a pair $(H_1, H_2) \in \cJ \times \cJ$ \emph{good} if $H_1 \cup H_2$ crosses $\delta(U)$; the two joins may coincide.

\paragraph{Reduction to good pairs.}
It suffices to find a probability distribution over good pairs with $\E[\chi^{H_1} + \chi^{H_2}] \le y$. Indeed, choosing $J$ uniformly from $\{H_1, H_2\}$ then gives $\E[\chi^J] \le y/2$, and since one of $H_1, H_2$ crosses $\delta(U)$, also $\P[J \cap \delta(U) \neq \emptyset] \ge 1/2$.

\paragraph{Reduction to costs.}
Let $K$ be the convex hull of the vectors $\chi^{H_1} + \chi^{H_2}$ over all good pairs, plus the nonnegative orthant. The distribution we need exists exactly when $y \in K$. The set $K$ is closed and convex, and it is nonempty by the case $d = 0$ of the argument below. If $y \notin K$, a separating hyperplane yields $d \in \R^E$ with $d^\top y < d^\top z$ for all $z \in K$; since $K$ is closed under adding nonnegative vectors, $d \ge 0$. Hence it suffices to show that for every $d \in \R_{\ge 0}^E$ there is a good pair with
\begin{equation}\label{eq:cut-crossing-dual}
d(H_1) + d(H_2) \le d^\top y.
\end{equation}

\paragraph{Flipping cycles of a cheapest join.}
Fix $d \ge 0$ and let $J_0 \in \cJ$ be a $Q$-join of minimum $d$-cost. Two copies of $J_0$ cost $2d(J_0)$, which leaves a budget of $d^\top y - 2d(J_0)$. For a cycle $C$, the set $J_0 \symdiff C$ is again a $Q$-join, and its cost is $d(J_0) + d'(C)$, where
\[
d'_e := \begin{cases} -d_e & e \in J_0, \\ d_e & e \notin J_0 \end{cases}
\]
records the change in cost when $e$ is flipped. By optimality of $J_0$, $d'(C) \ge 0$ for every cycle $C$. Let $w := |y - 2\chi^{J_0}|$, that is,
\[
w_e := \begin{cases} 2 - y_e & e \in J_0, \\ y_e & e \notin J_0. \end{cases}
\]
Then $(d')^\top w = d^\top y - 2d(J_0)$ is exactly the budget. Since $y_e \le 1$ for every edge $e$, we have $w \ge y$, so $w(\delta(S)) \ge 2$ for every cut $\delta(S)$, and in particular $w$ satisfies~\eqref{eq:ab-cond} for any choice of $a \neq b$. It also satisfies~\eqref{eq:cut-cond}: for $e \in \delta(S) \setminus J_0$, we have $2w_e = 2y_e \le 2 \le w(\delta(S))$, and for $e \in \delta(S) \cap J_0$,
\[
w(\delta(S)) \ge w_e + y(\delta(S) \setminus \{e\}) \ge (2 - y_e) + (2 - y_e) = 2w_e.
\]

\paragraph{Choosing an affordable flip.}
Choose $a \in U$ and $b \notin U$, so that $\delta(U)$ is an $a$-$b$ cut, and apply \Cref{lem:cycle-decomp} to $(G, w, a, b)$. The resulting cycles satisfy
\[
\sum_C \mu_C\, d'(C) = (d')^\top w
\qquad \text{and} \qquad
\sum_{C \,:\, C \cap \delta(U) \neq \emptyset} \mu_C \ge 1.
\]
Since $(d')^\top w = d^\top y - 2d(J_0)$, the first equation is~\eqref{eq:intro-flips} evaluated under the cost $d$. In particular $(d')^\top w \ge 0$, since every $d'(C) \ge 0$. If $J_0$ crosses $\delta(U)$, take $H_1 = H_2 = J_0$. Otherwise, $(J_0 \symdiff C) \cap \delta(U) = C \cap \delta(U)$ for every cycle $C$, so flipping $C$ produces a join that crosses $\delta(U)$ whenever $C$ does. The cycles that cross $\delta(U)$ have total coefficient at least $1$, and since every $d'(C) \ge 0$, their total weighted cost is at most $(d')^\top w$; so one of them, $C$, satisfies $d'(C) \le (d')^\top w$. Take $H_1 := J_0 \symdiff C$ and $H_2 := J_0$. In both cases the pair is good, and $d(H_1) + d(H_2) \le 2d(J_0) + (d')^\top w = d^\top y$. This proves~\eqref{eq:cut-crossing-dual} and hence \Cref{lem:cut-crossing}.
\end{proof}

%======================================================================
\section{Proof of the Cycle Decomposition Lemma}\label{sec:cycle-decomp}
%======================================================================

We prove \Cref{lem:cycle-decomp} by induction on $|V|$. \Cref{sec:cd-reductions} handles three situations in which $w$ splits into smaller instances: a disconnected support, a non-singleton cut that is tight for~\eqref{eq:cut-cond}, and a vertex of degree two. \Cref{sec:cd-extreme} shows that it suffices to treat extreme points of the polyhedron defined by~\eqref{eq:cut-cond} and~\eqref{eq:ab-cond}, and analyzes an extreme point to which no reduction applies. Uncrossing shows that any maximal chain of tight $a$-$b$ cuts determines all tight $a$-$b$ constraints, and counting tight constraints against edges then forces a rigid structure: every vertex has degree three and a unique edge carrying half of its weighted degree, and every middle layer of every maximal chain, that is, every set of vertices between two consecutive cuts of the chain, has exactly two vertices. \Cref{sec:cd-finish} shows that the half-weight edge at $a$ must go to $b$, since otherwise it would create a middle layer with a single vertex; and if it goes to $b$, the conclusion is immediate.

\subsection{Induction and Reductions}\label{sec:cd-reductions}

\paragraph{Base case ($|V| = 2$).}
Every edge joins $a$ and $b$, and the only cut is $E$, with $w(E) \ge 2$. By \Cref{lem:ordinary-cycle}, $w$ decomposes into cycles of length $2$, each crossing $E$, with total coefficient $w(E)/2 \ge 1$.

Now let $|V| \ge 3$, and let $G_+ := (V, \supp(w))$ be the \emph{support graph}.

\paragraph{Disconnected support.}
By~\eqref{eq:ab-cond}, $a$ and $b$ lie in the same connected component $G_1$ of $G_+$. If $G_+$ is disconnected, apply induction to $G_1$ and \Cref{lem:ordinary-cycle} to the other components; their hypotheses hold because every cut of a component extends to a cut of $G$ of the same weight, by placing the other components on one side. Every $a$-$b$ cut of $G$ restricts to an $a$-$b$ cut of $G_1$, so~\eqref{eq:cycle-decomp-conc} holds. From now on, $G_+$ is connected.

\paragraph{A non-singleton tight cut.}
Suppose some cut $\delta(X)$ with $|X| \ge 2$ and $|V \setminus X| \ge 2$ contains an edge $f = \{v_1, v_2\}$ ($v_1 \in X$, $v_2 \notin X$) with $2 w_f = w(\delta(X))$, so that~\eqref{eq:cut-cond} holds with equality. Form $G_1$ by contracting $V \setminus X$ into a vertex $z_1$, and $G_2$ by contracting $X$ into a vertex $z_2$, keeping the cut edges and deleting loops. Both have fewer vertices than $G$, and since their cuts correspond to cuts of $G$, both satisfy~\eqref{eq:cut-cond}.
\begin{itemize}[itemsep=1pt]
\item If $a$ and $b$ lie on the same side, say $a, b \in X$, apply induction to $(G_1, a, b)$ and \Cref{lem:ordinary-cycle} to $G_2$.
\item If $a \in X$ and $b \notin X$, apply induction to $(G_1, a, z_1)$ and to $(G_2, z_2, b)$; condition~\eqref{eq:ab-cond} carries over to both because their $a$-$z_1$ and $z_2$-$b$ cuts correspond to $a$-$b$ cuts of $G$.
\end{itemize}
Fix the resulting decompositions of $G_1$ and $G_2$, discarding cycles with coefficient $0$. In the decomposition of $G_1$, every cycle through $z_1$ uses exactly two edges of $\delta(X)$, so the cycles through $z_1$ have total coefficient $w(\delta(X))/2 = w_f$. The cycles containing $f$ also have total coefficient $w_f$, so every cycle through $z_1$ uses $f$ together with one other edge $g \in \delta(X) \setminus \{f\}$, and for each such $g$ the cycles using $\{f, g\}$ have total coefficient $w_g$. The same holds at $z_2$ in $G_2$. Pair the cycles using $\{f, g\}$ in $G_1$ with those using $\{f, g\}$ in $G_2$ in portions of equal coefficient. Deleting $z_1$ and $z_2$ and joining the two remaining paths (either of which may be a single vertex) through $f$ and $g$ yields cycles of $G$, which together with the cycles avoiding $z_1$ and $z_2$ decompose $w$.

We verify~\eqref{eq:cycle-decomp-conc} for an $a$-$b$ cut $\delta(U)$.
\begin{itemize}[itemsep=1pt]
\item Suppose $a, b \in X$. Project $U$ to $G_1$ by placing $z_1$ on the same side as $v_1$; this gives an $a$-$b$ cut of $G_1$, crossed by cycles of total coefficient at least $1$. Such a cycle either avoids $z_1$, and then it crosses $\delta(U)$, or it visits $z_1$ and uses $f = \{v_1, z_1\}$. In the latter case $v_1$ and $z_1$ lie on the same side, so the cycle contains a vertex $v' \in X$ on the other side, and the glued cycles in $G$, which contain $v_1$ and $v'$, cross $\delta(U)$.
\item Suppose $a \in X$ and $b \notin X$. If $f \in \delta(U)$, the cycles containing $f$ have total coefficient $w_f = w(\delta(X))/2 \ge 1$, as $\delta(X)$ is an $a$-$b$ cut. If $f \notin \delta(U)$, then $v_1$ and $v_2$ lie on the same side of $\delta(U)$, and one of $a, b$ lies on the other side. Project onto the graph containing that designated vertex, placing its contracted vertex on the side of the endpoint of $f$. This gives an $a$-$z_1$ cut of $G_1$ or a $z_2$-$b$ cut of $G_2$, and the argument of the previous item applies.
\end{itemize}

\paragraph{A vertex of degree two.}
Connectivity rules out vertices of degree $0$ in $G_+$, and~\eqref{eq:cut-cond} rules out vertices of degree $1$. Suppose a vertex $v$ has degree $2$ in $G_+$, with incident edges $e_1, e_2$. Condition~\eqref{eq:cut-cond} at $\delta(v)$ forces $w_{e_1} = w_{e_2} =: \alpha > 0$. If $e_1$ and $e_2$ go to the same neighbor $z$, set aside the cycle $\{e_1, e_2\}$ with coefficient $\alpha$, and let $G'$ be $G_+ - v$. If $e_1 = \{v, z_1\}$ and $e_2 = \{v, z_2\}$ with $z_1 \neq z_2$, let $G'$ be obtained by replacing $v, e_1, e_2$ by a single edge $e^* = \{z_1, z_2\}$ of weight $\alpha$; at the end, every cycle through $e^*$ is expanded back through $e_1, e_2$. Every cut of $G'$ corresponds, by placing $v$ on the side of $z$ (or $z_1$), to a cut of $G_+$ with the same weight, so $G'$ satisfies~\eqref{eq:cut-cond}.
\begin{itemize}[itemsep=1pt]
\item If $v \notin \{a, b\}$, apply induction to $(G', a, b)$. Every $a$-$b$ cut of $G$ restricts to an $a$-$b$ cut of $G'$, and a cycle of $G'$ crossing the restricted cut still crosses the original cut after expansion, so~\eqref{eq:cycle-decomp-conc} is preserved.
\item If $v \in \{a, b\}$, say $v = a$, then~\eqref{eq:ab-cond} at $\delta(a)$ gives $2\alpha \ge 2$, so $\alpha \ge 1$. Every cycle through $a$ uses both $e_1$ and $e_2$, so an $a$-$b$ cut that contains $e_1$ or $e_2$ is crossed by cycles of total coefficient $\alpha \ge 1$. If $b$ is a neighbor of $a$ in $G_+$, then $e_1$ or $e_2$ joins $a$ and $b$ and lies in every $a$-$b$ cut, and any decomposition from \Cref{lem:ordinary-cycle} applied to $G$ suffices. Otherwise, move the designation from $a$ to $z$ (or $z_1$). A cut of $G'$ separating $z$ (or $z_1$) from $b$ corresponds, with $a$ on the side of $z$ (or $z_1$), to an $a$-$b$ cut of $G$, so it has weight at least $2$, and induction applies to $(G', z, b)$ (or $(G', z_1, b)$). An $a$-$b$ cut of $G$ that keeps $z$ (or $z_1$) on the side of $a$ restricts to such a cut of $G'$; every other $a$-$b$ cut contains $e_1$ and is covered by the cycles through $a$.
\end{itemize}

\subsection{Extreme Points and Counting Tight Constraints}\label{sec:cd-extreme}

For fixed $G = (V, E)$ with $|V| \ge 3$ and fixed $a \neq b$, let
\[
\cP := \big\{w \in \R_{\ge 0}^E : w \text{ satisfies~\eqref{eq:cut-cond} and~\eqref{eq:ab-cond}}\big\}.
\]
This polyhedron contains no line, so by the Minkowski--Weyl theorem every $w \in \cP$ is a convex combination of extreme points of $\cP$ plus a vector $r$ of the recession cone $\rec(\cP)$. Every $r \in \rec(\cP)$ satisfies~\eqref{eq:cut-cond}, so it is a nonnegative combination of cycles by \Cref{lem:ordinary-cycle}. A convex combination of decompositions satisfying~\eqref{eq:cycle-decomp-conc}, plus further cycles, again satisfies~\eqref{eq:cycle-decomp-conc}. Hence it suffices to prove the lemma for extreme points of $\cP$. If one of the reductions of \Cref{sec:cd-reductions} applies to an extreme point, the induction proves the lemma for it.

So let $w$ be an extreme point of $\cP$ to which none of the reductions of \Cref{sec:cd-reductions} applies, and let $E_+ := \supp(w)$; the restriction of $w$ to $E_+$ is an extreme point of the analogous polyhedron on $E_+$, since extending its points by zeros maps them into $\cP$. Then $G_+ = (V, E_+)$ is connected, every vertex $v$ has degree $\degp(v) \ge 3$ in $G_+$, and every cut that is tight for~\eqref{eq:cut-cond} is a singleton cut $\delta(v)$. Moreover, each vertex $v$ has at most one incident edge $e$ with $2 w_e = w(\delta(v))$, since two such edges would leave no weight for a third incident edge. We call such an edge a \emph{half-weight edge} at $v$.

Let $\cZ := \{Z \subsetneq V : a \in Z,\; b \notin Z,\; w(\delta(Z)) = 2\}$ be the set of sides containing $a$ of the $a$-$b$ cuts that are tight for~\eqref{eq:ab-cond}.

\begin{lemma}\label{lem:uncrossing}
The family $\cZ$ is nonempty. For every inclusion-maximal chain $Z_1 \subsetneq \cdots \subsetneq Z_m$ in $\cZ$, the vectors $\chi^{\delta(Z_1)}, \dots, \chi^{\delta(Z_m)}$, restricted to $E_+$, span the restrictions of all vectors $\chi^{\delta(Z)}$ with $Z \in \cZ$.
\end{lemma}

\begin{proof}
If $\cZ = \emptyset$, then $(1 \pm \varepsilon)w \in \cP$ for small $\varepsilon > 0$, contradicting extremality. For incomparable $Z, Z' \in \cZ$, that is, neither contains the other, both $Z \cap Z'$ and $Z \cup Z'$ contain $a$ and not $b$, so submodularity gives
\[
4 = w(\delta(Z)) + w(\delta(Z')) = w(\delta(Z \cap Z')) + w(\delta(Z \cup Z')) + 2 w(Z \setminus Z', Z' \setminus Z) \ge 4.
\]
Hence $Z \cap Z', Z \cup Z' \in \cZ$, no edge of $E_+$ joins $Z \setminus Z'$ and $Z' \setminus Z$, and $\chi^{\delta(Z)} + \chi^{\delta(Z')} = \chi^{\delta(Z \cap Z')} + \chi^{\delta(Z \cup Z')}$ on $E_+$.

Suppose some $U \in \cZ$ has $\chi^{\delta(U)}$ outside the span of the chain vectors on $E_+$, and choose such a $U$ with the minimum number $\nu(U)$ of chain members incomparable with $U$. Maximality of the chain rules out $\nu(U) = 0$. Pick a chain member $Z_j$ incomparable with $U$. By the identity above, for one of $U' \in \{U \cap Z_j, U \cup Z_j\}$, the vector $\chi^{\delta(U')}$ also lies outside the span. Every chain member $Z_i$ comparable with $U$ is also comparable with $Z_j$, and since $U$ and $Z_j$ are incomparable, $Z_i$ either lies inside both or contains both; hence $Z_i$ is comparable with $U'$. Moreover, $Z_j$ is comparable with $U'$. Thus $\nu(U') < \nu(U)$, a contradiction.
\end{proof}

An inclusion-maximal chain $Z_1 \subsetneq \cdots \subsetneq Z_m$ in $\cZ$ partitions $V$ into $m + 1$ nonempty \emph{layers}
\[
\Lambda_0 := Z_1, \qquad \Lambda_i := Z_{i+1} \setminus Z_i \quad (1 \le i \le m - 1), \qquad \Lambda_m := V \setminus Z_m,
\]
of which $\Lambda_0$ and $\Lambda_m$ are the \emph{end layers} and $\Lambda_1, \dots, \Lambda_{m-1}$ are the \emph{middle layers}. For every middle layer, $w(\delta(Z_i)) = 2 = w(\delta(Z_{i+1}))$ implies the \emph{layer balance}
\begin{equation}\label{eq:layer-balance}
w(Z_i, \Lambda_i) = w(\Lambda_i, V \setminus Z_{i+1}).
\end{equation}

\begin{figure}[htbp]
\centering
\begin{tikzpicture}[
  v/.style={circle, fill=black!80, inner sep=1.4pt},
  lay/.style={draw=black!40, rounded corners=4pt, fill=blue!4},
  cut/.style={red!65!black, dashed, thick},
  lab/.style={font=\scriptsize}
]
  % panel (a)
  \foreach \x in {0,1.6,3.2,6.3,7.9} \fill[blue!4, rounded corners=4pt] (\x-0.38,-0.7) rectangle (\x+0.38,0.7);
  \node[v, label={[lab]left:$a$}] at (0,0) {};
  \node[v] at (1.6,0.35) {}; \node[v] at (1.6,-0.35) {};
  \node[v] at (3.2,0.35) {}; \node[v] at (3.2,-0.35) {};
  \node[font=\small] at (4.75,0) {$\cdots$};
  \node[v] at (6.3,0.35) {}; \node[v] at (6.3,-0.35) {};
  \node[v, label={[lab]right:$b$}] at (7.9,0) {};
  \foreach \x/\t in {0.8/{$\delta(Z_1)$},2.4/{$\delta(Z_2)$},4.0/{$\delta(Z_3)$},5.5/{$\delta(Z_{m-1})$},7.1/{$\delta(Z_m)$}} {
    \draw[cut] (\x,-0.85) -- (\x,0.85);
    \node[lab, red!65!black] at (\x,1.08) {\t};
  }
  \foreach \x/\t in {0/{$\Lambda_0$},1.6/{$\Lambda_1$},3.2/{$\Lambda_2$},6.3/{$\Lambda_{m-1}$},7.9/{$\Lambda_m$}}
    \node[lab] at (\x,-0.95) {\t};
  \node[font=\small] at (3.95,-1.45) {(a)};
  % panel (b)
  \begin{scope}[xshift=9.6cm]
    \fill[blue!4, rounded corners=4pt] (-0.38,-0.7) rectangle (0.38,0.7);
    \fill[blue!4, rounded corners=4pt] (1.22,-0.7) rectangle (1.98,0.7);
    \node[v, label={[lab]left:$a$}] (a) at (0,0) {};
    \node[v, label={[lab]right:$v$}] (vv) at (1.6,0) {};
    \draw[very thick, teal!65!black] (a) -- node[lab, above, pos=0.27] {$e$} (vv);
    \node[font=\small] at (3.0,0) {$\cdots$};
    \node[v, label={[lab]right:$b$}] at (4.0,0) {};
    \draw[cut] (0.8,-0.85) -- (0.8,0.85);
    \node[lab, red!65!black] at (0.8,1.08) {$\delta(\{a\})$};
    \draw[cut] (2.4,-0.85) -- (2.4,0.85);
    \node[lab, red!65!black] at (2.4,1.08) {$\delta(Z)$};
    \node[lab] at (0,-0.95) {$\{a\}$};
    \node[lab] at (1.6,-0.95) {$\{v\}$};
    \node[font=\small] at (2.0,-1.45) {(b)};
  \end{scope}
\end{tikzpicture}
\caption{(a)~The layers $\Lambda_0, \dots, \Lambda_m$ of an inclusion-maximal chain $Z_1 \subsetneq \cdots \subsetneq Z_m$ in $\cZ$; each middle layer $\Lambda_i$ lies between the cuts $\delta(Z_i)$ and $\delta(Z_{i+1})$. At an extreme point to which no reduction applies, \Cref{lem:tight-structure} forces the end layers to be $\{a\}$ and $\{b\}$ and every middle layer to have exactly two vertices, as drawn. (b)~If the half-weight edge $e$ at $a$ ends at a vertex $v \neq b$, then $Z = \{a, v\} \in \cZ$, and a maximal chain through $\{a\} \subsetneq Z$ has the middle layer $\{v\}$ with a single vertex, which~(a) rules out (\Cref{sec:cd-finish}).}\label{fig:layers}
\end{figure}
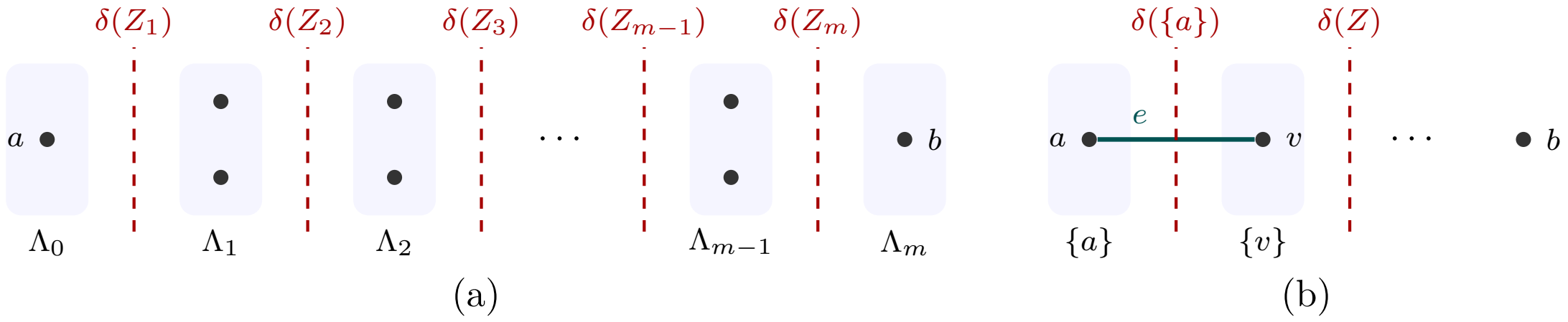

An extreme point of $\cP$ is determined by its tight constraints: on $E_+$, they have rank $|E_+|$. Every vertex has degree at least $3$ in $G_+$, so $|E_+| \ge \frac{3}{2}|V|$. On the other hand, the tight constraints of~\eqref{eq:cut-cond} live on singleton cuts, at most one at each vertex, namely at its half-weight edge, so they have rank at most $|V|$; and the tight $a$-$b$ cut constraints have rank at most $m$ by \Cref{lem:uncrossing}. Hence $m \ge \frac{1}{2}|V|$, and the $m + 1$ layers have fewer than two vertices on average. The next lemma shows that this count leaves no slack, which forces a rigid structure (\Cref{fig:layers}(a)).

\begin{lemma}\label{lem:tight-structure}
Let $w$ be an extreme point of $\cP$ to which no reduction applies, and let $Z_1 \subsetneq \cdots \subsetneq Z_m$ be any inclusion-maximal chain in $\cZ$. Then $m \ge 2$ and $|V| = 2m \ge 4$; the end layers are $\Lambda_0 = \{a\}$ and $\Lambda_m = \{b\}$; every middle layer has exactly two vertices; and every vertex $v$ has $\degp(v) = 3$ and a half-weight edge.
\end{lemma}

\begin{proof}
We first show that a middle layer $\Lambda_i = \{v\}$ with a single vertex contributes no new tight constraint at $v$. If $v$ has a half-weight edge $e$, then by~\eqref{eq:layer-balance} the edges from $v$ to the left and the edges from $v$ to the right each carry weight $\frac{1}{2} w(\delta(v)) = w_e$, so $e$ is the only edge of $E_+$ on its side of $v$. Hence
\[
2\chi^{\{e\}} - \chi^{\delta(v)} = \pm\big(\chi^{\delta(Z_i)} - \chi^{\delta(Z_{i+1})}\big) \quad \text{on } E_+:
\]
here the sign is $+$ if $e$ joins $v$ to $Z_i$ and $-$ otherwise. Edges that skip $v$ cancel in the difference, which is then $+1$ on $e$ and $-1$ on the edges at $v$ on the other side. So the tight constraint of~\eqref{eq:cut-cond} at $\delta(v)$ is spanned by the chain constraints.

Set $\eta_v := 1$ if $v$ has a half-weight edge and is not a single-vertex middle layer, and $\eta_v := 0$ otherwise. The tight constraints at $w$ on $E_+$ are the tight $a$-$b$ cut constraints and the tight constraints of~\eqref{eq:cut-cond}, which live on singleton cuts. By \Cref{lem:uncrossing} and the previous paragraph, their rank is at most $m + \sum_{v \in V} \eta_v$. As $w$ is an extreme point, this rank is $|E_+|$, so
\[
\frac{1}{2}\sum_{v \in V} \degp(v) = |E_+| \le m + \sum_{v \in V} \eta_v
\quad \Longleftrightarrow \quad
\sum_{v \in V} \Big(\frac{\degp(v)}{2} - \eta_v\Big) \le m.
\]
Since $\degp(v) \ge 3$ and $\eta_v \in \{0, 1\}$, every vertex contributes at least $\frac{1}{2}$ to the left-hand side. Hence each end layer contributes at least $\frac{1}{2}$, a single-vertex middle layer contributes at least $\frac{3}{2}$ (as $\eta_v = 0$ there), and every other middle layer contributes at least $1$. Summing over the $m + 1$ layers,
\[
m \ge \sum_{v \in V} \Big(\frac{\degp(v)}{2} - \eta_v\Big) \ge \frac{1}{2} + (m - 1) + \frac{1}{2} = m.
\]
Equality must hold throughout: both end layers are single vertices, every middle layer has exactly two vertices, and every vertex has $\degp(v) = 3$ and $\eta_v = 1$. Since $|V| \ge 3$, we get $m \ge 2$ and $|V| = 1 + 2(m - 1) + 1 = 2m \ge 4$.
\end{proof}

\subsection{Completing the Induction}\label{sec:cd-finish}

Let $w$ be an extreme point of $\cP$ to which no reduction applies, and let $e = \{a, v\}$ be the half-weight edge at $a$ given by \Cref{lem:tight-structure}. Since $\{a\}$ is the first layer of a maximal chain, $\{a\} \in \cZ$, so $w(\delta(a)) = 2$ and $w_e = 1$.

If $v = b$, any decomposition $w = \sum_C \mu_C \chi^C$ from \Cref{lem:ordinary-cycle} satisfies~\eqref{eq:cycle-decomp-conc}. Indeed, every $a$-$b$ cut $\delta(U)$ contains $e$, so the cycles through $e$ alone give
\[
\sum_{C \,:\, C \cap \delta(U) \neq \emptyset} \mu_C
\ \ge\ \sum_{C \,:\, e \in C} \mu_C
\ =\ w_e \ =\ 1.
\]

Suppose instead that $v \neq b$, and let $Z := \{a, v\}$. We claim that $Z \in \cZ$. Let $f$ be the half-weight edge at $v$. Moving $a$ to the side of $v$ cannot increase the weight of the cut $\delta(v)$, since the edge $e$ alone carries half of the weight at $a$. Writing $w(a, v)$ for the total weight of the edges between $a$ and $v$, so that $w(a, v) \ge w_e = 1$, we get
\[
w(\delta(Z)) = w(\delta(v)) + 2 - 2w(a, v) \le w(\delta(v)) = 2w_f.
\]
If $f \in \delta(Z)$, then~\eqref{eq:cut-cond} would give the reverse inequality, and equality would make $\delta(Z)$ a cut tight for~\eqref{eq:cut-cond} with both sides of size at least $2$, since $|V| \ge 4$. No reduction applies to $w$, so this is impossible. Thus $f$ joins $v$ to $a$, and~\eqref{eq:cut-cond} at $\delta(a)$ gives $2w_f \le w(\delta(a)) = 2$. Since $\delta(Z)$ is an $a$-$b$ cut, \eqref{eq:ab-cond} now gives
\[
2 \ \le\ w(\delta(Z)) \ \le\ 2w_f \ \le\ 2,
\]
so $Z \in \cZ$.

\Cref{lem:tight-structure} holds for every inclusion-maximal chain, and we now use a chain that contains $Z$. Extend $\{a\} \subsetneq Z$ to an inclusion-maximal chain in $\cZ$. No set lies strictly between $\{a\}$ and $Z$, and $Z \neq V \setminus \{b\}$ because $|V| \ge 4$. Hence $Z \setminus \{a\} = \{v\}$ is a middle layer with a single vertex, contradicting \Cref{lem:tight-structure}. This completes the induction and proves \Cref{lem:cycle-decomp}. \qed

%======================================================================
\section{Conclusion}\label{sec:conclusion}
%======================================================================

We proved that the integrality gap of the Held--Karp relaxation for Path TSP is $3/2$, with a deterministic polynomial-time rounding algorithm. Since the guarantee of our algorithm is relative to the Held--Karp bound, it can replace earlier LP-relative algorithms for Path TSP wherever they are used as a black box. For example, using it in the threshold rounding of An, Kleinberg, and Shmoys~\cite{AnKleinbergShmoys2015} within the algorithm of Blauth, Klein, and N\"agele~\cite{BlauthKleinNagele2025} for the prize-collecting stroll improves their LP-relative guarantee from $1.6662$ to $1.6659$ (choosing the threshold rounding, with threshold $0.947$, with probability $0.0095$). Consequently, the integrality gap of the natural LP relaxation for the prize-collecting stroll is at most $1.6659$. In previous work, we obtained a better guarantee against the optimum by reducing the prize-collecting stroll to prize-collecting TSP~\cite{Li2026PCS}.

The Cycle Decomposition Lemma (\Cref{lem:cycle-decomp}), which strengthens Seymour's description of nonnegative combinations of cycles~\cite{Seymour1979}, may also be useful in other rounding algorithms in which a parity correction must cross prescribed cuts.

%======================================================================
\section*{AI Use Statement}
%======================================================================

Following An, Kleinberg, and Shmoys~\cite{AnKleinbergShmoys2015} and Seb\H{o} and van Zuylen~\cite{SeboVanZuylen2019}, the author asked whether one could sample a spanning tree from $x$, raise the narrow cuts directly to value $2$, bound the cost of the parity correction by half of the raised vector, and use the connectivity provided by the parity correction to drop enough tree edges for the saved cost to offset the extra cost of raising the narrow cuts. Guided by this idea, conversations with Claude Opus (Anthropic), Gemini Neon (Google), and GPT Astra and GPT Sol (OpenAI) led the author to attempt a proof of a stronger cycle decomposition; in particular, GPT Astra assisted with the proof of this cycle decomposition, the Cycle Decomposition Lemma (\Cref{lem:cycle-decomp}). The author then used this lemma to prove the upper bound of $3/2$ on the integrality gap. These models also assisted with the writing of this paper. Codex (OpenAI) was used to formally verify the main result in Lean~4; the formalization is archived at~\cite{LiLean2026}, and its source code is available at \url{https://github.com/HongLiMath/path-tsp-integrality-gap}. The author takes full responsibility for the content of this paper.

%======================================================================

\end{document}